\documentclass[unnumsec,webpdf,modern,medium]{template}
\onecolumn
\usepackage{fancyhdr,amsmath,amssymb, amsthm,mathtools,dsfont}
\usepackage{amsfonts}
\usepackage{bbm,bm}
\usepackage{graphicx}
\usepackage{algorithm}
\usepackage[export]{adjustbox}
\usepackage[british]{babel}


\theoremstyle{thmstyleone}
\newtheorem{theorem}{Theorem}
\newtheorem{proposition}[theorem]{Proposition}
\theoremstyle{thmstyletwo}
\newtheorem{example}{\bf Example}
\newtheorem{remark}{\bf Remark}
\theoremstyle{thmstylethree}
\newtheorem{definition}{Definition}

\newtheorem{assumption}{Assumption}
\newtheorem{lemma}[theorem]{Lemma}
\usepackage[
    left=1.2cm,
    right=1.2cm,
    top=1.7cm,
    bottom=2.3cm
    ]{geometry}

\newcommand{\D}{{\rm d}}
\newcommand{\iid}{\stackrel{\mbox{\scriptsize iid}}{\sim}}

\newcommand{\E}{E}

\newcommand{\N}{\mathbb{N}}
\newcommand{\R}{\mathbb{R}}

\usepackage{xcolor}

\definecolor{RevA}{HTML}{B00020} 

\newif\ifshowrevs
\showrevstrue

\usepackage{pgfpages}

\pgfpagesuselayout{resize to}[
    physical paper width=\paperwidth,
    physical paper height=\paperheight,
    border shrink=1cm
]

\begin{document}
\pagestyle{plain}
\copyrightyear{}
\pubyear{}
\appnotes{$_.$}

\firstpage{1}

\setcounter{secnumdepth}{4}

\fontsize{10}{13.3}\selectfont

\title[Approximation of posterior distributions via modulation over equivalence classes]{Approximation of posterior distributions via modulation over equivalence classes}

\author[1]{Francesco Pozza}
\author[2]{Giacomo Zanella}
\author[2]{Daniele Durante}

\authormark{Pozza, Zanella and Durante}

\address[1]{\orgdiv{School of Mathematics and Statistics},  \orgname{University College Dublin},  \country{IE}}
\address[2]{\orgdiv{Department of Decision Sciences and Bocconi Institute for Data Science and Analytics}, \orgname{Bocconi University},  \country{IT}}

\corresp[]{Correspondence: Francesco Pozza, University College Dublin. Email: \href{francesco.pozza@ucd.ie}{francesco.pozza@ucd.ie}
\vspace{-10pt}
}

\abstract{
\begin{adjustwidth}{0cm}{-1.95cm}
\fontsize{11}{13}\selectfont
Recent improvements of classical posterior approximations range from targeted generalizations prioritizing tractability to highly flexible constructions achieving accuracy gains at higher computational cost and complexity. Motivated by the complementary strengths and limitations of these alternative directions, we introduce a novel framework that mediates between the two by exploiting a disintegrated representation of the target posterior over equivalence classes, chosen to induce tractable within-class conditionals. This representation motivates a general and modular strategy for improving any existing approximation by employing its renormalization over the equivalence classes as a surrogate of the posterior marginal assigned to such classes, while retaining the exact conditional. The resulting posterior-modulated approximation enjoys guarantees of increased accuracy in finite samples under any $f$-divergence, asymptotic improvements in convergence rates, tractable i.i.d. sampling schemes and a direct interpretation of the posterior modulation factor as a Markov transition kernel which is invariant with respect to the posterior.~This~latter property facilitates the design of effective approximations that balance accuracy and computational tractability. In hierarchical semiparametric~logistic~regression,~the~proposed~framework~provides~approximations that improve upon popular alternatives, while achieving competitive or superior performance relative to Markov chain Monte Carlo methods under~a~matched~number~of~target~evaluations.
\end{adjustwidth}
}

\maketitle

\fontsize{12}{20.6}\selectfont

\vspace{-8pt}
\section{\Large 1. Introduction}\label{sec_1}
\vspace{-5pt}

Deterministic approximations provide established solutions for Bayesian inference when the posterior distribution is analytically intractable \citep{blei2017variational,intro_vehtari2020,chopin2017leave}. The appeal of this perspective lies in replacing the target posterior with a simpler surrogate distribution that achieves an effective balance between approximation accuracy and tractability of the resulting computations and inferences \citep[see,][]{intro_bishop2006}.

Within such a framework, popular solutions typically prioritize tractability by relying~on Gaussian approximating families or mean-field factorizations. The former direction includes the Laplace approximation \citep[e.g,][Ch.~4.4]{intro_bishop2006}, Gaussian variational Bayes \citep{opper2009variational,intro_challis2013}, and standard implementations of expectation propagation \citep{minka2013expectation,intro_vehtari2020}, while the latter facilitates variational optimization and inference by imposing a factorized form for the approximating distribution, which enforces independence between selected groups of parameters \citep[][]{blei2017variational,kucukelbir2017automatic}. In regular parametric models inducing posterior distributions that do not exhibit substantial departures from these tractable families, both directions are effective and theoretically justified in asymptotic regimes under Bernstein--von Mises type results \citep[e.g.,][]{van2000asymptotic, kasprzak2022good,intro_spokoinypanov2025,intro_katsevichrigollet2024,intro_dehaene2018}. These guarantees, however, do not ensure that classical approximations adequately describe any posterior encountered in practice. In fact, in increasingly common hierarchical, nonlinear, and high-dimensional models, the resulting posterior often exhibits shapes~that~can~substantially depart from tractable families~at~the available sample size, thus limiting the accuracy of otherwise tractable approximations.

The above limitations have motivated recent extensions along a broad spectrum of flexibility, ranging from targeted modifications of classical approximating families to more~elaborate constructions~based~on~sequences of learned transformations applied to a starting tractable approximation. Relevant examples in the first group include solutions incorporating skewness \citep[][]{durante2023skewed,intro_tanchen2024,intro_zhou2024,pozza2026skew,kock2026variational}, partially-factorized relaxations of classical mean-field constructions \citep[][]{intro_hoffman2015,fasanoscalable,intro_goplerud2025}, and methods relying on local Gaussian expansions, such as the integrated nested Laplace approximation \citep{intro_rue2009} and delta-method variational inference \citep{intro_wangblei2013}. Conversely, the second group comprises normalizing flows and extensions of this framework \citep[][]{rezende2015variational,intro_kingma2016,wu2020stochastic,papamakarios2021normalizing,intro_xu2023}. These latter methods target the more expressive end of the flexibility spectrum through approximations that are obtained by transporting a tractable reference toward the actual posterior~via~a~sequence of invertible transformations parameterized and learned using neural networks.

These generalizations provide state-of-the-art advancements that offer different balances between flexibility and tractability. Targeted extensions of classical solutions can often be implemented with limited additional cost, but the resulting approximation may still be too restrictive for complex posteriors. Conversely, normalizing flows significantly~enlarge~the~flexibility potential. However, training the full sequence of transformations requires sophisticated implementations and substantial increments in computational effort. As such,~these~methods can be justified when the posterior exhibits pronounced departures from classical approximating families, but may be less attractive in routine Bayesian models where simpler extensions of these families are sufficient for obtaining an accurate characterization of the  posterior.

Motivated by these considerations, we introduce a novel framework for posterior approximation that lies between, and complements, the two directions described above. As clarified in Section~\ref{sec_2}, the core idea underlying its formalization and development consists in a disintegrated representation of the target posterior over the classes of an equivalence relation selected to induce tractable conditionals within each class. Therefore, this representation~separates the possibly intractable posterior marginal assigned to the different classes from a tractable modulation factor that determines how the posterior probability allocated to each class is distributed among its elements. As such, this representation naturally motivates approximating only the marginal component, while retaining the posterior modulation~factor~in~its exact form. In this way, the proposed framework has potential to gain accuracy~relative~to solutions targeting the whole posterior, while providing a general and modular strategy for correcting and improving any approximation derived under available methods. In Section~\ref{sec_3}, we show that this can be readily accomplished by employing the renormalization~of~the~available approximation over the equivalence \smash{classes as a surrogate of the posterior marginal assigned} to such classes. This yields a posterior-modulated version of the original approximation with  theoretical guarantees of improved accuracy in finite samples under any $f$-divergence, and a stochastic representation that enables an i.i.d. sampling scheme inheriting the tractability properties of the unperturbed approximation.

The proposed framework combines therefore a highly modular perspective with the possibility to cover a broad spectrum of flexibility controlled by the chosen equivalence relation. Simple classes, such as those generated by notions of symmetry involving two or more points, encompass as special cases the distributional constructions underlying recent skew-symmetric approximations \citep[e.g.,][]{durante2023skewed,pozza2026skew,kock2026variational,chen2026generalized}. Conversely, complex classes can substantially increase the flexibility of the approximation, extending it towards more expressive distributional shapes with potential to achieve improved accuracy. This latter increase in flexibility naturally comes at a higher computational cost, due to the evaluation of the posterior modulation over larger classes. As we clarify in Sections~\ref{sec_42} and \ref{sec_5}, this increase in computational burden can be mitigated under the proposed framework by exploiting a direct connection between the derived posterior modulation factor and posterior-invariant Markov transition kernels. Besides facilitating the design of effective perturbation mechanisms balancing flexibility and computational tractability, such a result is also central in the study of the theoretical properties of the proposed approximation, supporting both finite-sample accuracy guarantees and asymptotic improvements in convergence rates to the target posterior; see Section~\ref{sec_32}.  This connection with Markov transition kernels broadens the scope of our framework, which we further extend~within Section~\ref{sec_41} through a detailed discussion of its differences with respect to importance sampling. Such a comparison clarifies the bias-variance trade-off associated with the proposed correction, including settings in which the induced Monte Carlo estimators of posterior functionals can achieve substantial variance improvements relative to those of importance sampling. 

The empirical benefits of the proposed framework are illustrated in Section~\ref{sec_6} through an application to hierarchical semiparametric logistic regression, where we evaluate three practical implementations designed in Section~\ref{sec_5}. The first two employ sequential coordinate-wise or group-wise corrections, while in the third the equivalence classes are indexed~by~reflection centers estimated under a variational Bayes framework.~As shown empirically,~these~corrections yield improvements over classical Gaussian approximations and recent skew-symmetric perturbations, while displaying a superior or competitive performance when compared with Markov chain Monte Carlo solutions under a matched number of target evaluations. Section~\ref{sec_7} concludes by discussing promising research directions arising from the proposed framework.

\vspace{10pt}

\section{\Large 2. Posterior Disintegration over Equivalence Classes}\label{sec_2}
\vspace{2pt}

\subsection{\Large 2.1 Disintegrated representation}\label{sec_21}

Let $\theta$ be the parameter of a Bayesian model having posterior distribution $\pi$ on $(\R^d,\mathcal B(\R^d))$, where $\mathcal B(\R^d)$ denotes the Borel $\sigma$-algebra of $\R^d$. With a slight abuse of notation, we denote the density of $\pi$ as $\pi(\theta) = \tilde{\pi}(\theta)/Z_{\pi}$, where the unnormalized posterior density $\tilde{\pi}(\theta)$, given~by the product between prior and likelihood, is assumed to be evaluable pointwise, while $Z_{\pi} = \int  \tilde{\pi}(\theta) d \theta $ need not be available in closed form.

Recalling Section~\ref{sec_1}, our goal is to obtain an improved characterization of $\pi$~from~the~direct perturbation of an already-available approximation $q$ through a scheme that exploits a disintegrated representation of $\pi$ over the classes of a suitably-selected equivalence relation $\equiv$. The latter is defined as a reflexive, symmetric and transitive relation on $\R^d$ which partitions the parameter space into the disjoint equivalence classes
$$
 [\theta]_{\equiv}=\{\theta'\in\R^d:\theta'\equiv \theta\}.
$$
In the following, we write $ \overline{\Theta}=\{[\theta]_{\equiv}:\theta\in\R^d\}$ for the quotient space, with $\bar{\theta} \in  \overline{\Theta}$ denoting a generic element of  $\bar{\Theta}$, and define the map $r_{\equiv} \, : \, \R^d \to \overline{\Theta}$  as $r_{\equiv}(\theta):=[\theta]_{\equiv}$~for notational convenience.  We assume that $\overline{\Theta}$ is equipped with a $\sigma$-algebra $\mathcal B(\overline{\Theta})$ such that $(\overline{\Theta},\mathcal B(\overline{\Theta}))$ is a standard Borel space and $r_{\equiv}:(\R^d,\mathcal B(\R^d))\to (\overline{\Theta},\mathcal B(\overline{\Theta}))$ is measurable. Under these settings, the disintegration theorem \citep[see, e.g.,][]{simmons2012conditional} can be employed to derive the following decomposition of the target posterior $\pi$, which motivates our methodological contribution. 

\begin{definition}[Posterior disintegration over equivalence classes]\label{def:posterior-disintegration}
\em Let $\pi$ denote a target posterior distribution and $\equiv$ a prespecified equivalence relation. Define the marginal posterior distribution over the equivalence classes as the pushforward measure
\begin{equation*}\label{eq:pushforward}
 \bar\pi(B)=\pi \big(r_{\equiv}^{-1}(B) \big),\qquad B\in\mathcal B(\overline{ \Theta}),
\end{equation*}
where $r_{\equiv}^{-1}(B)=\{\theta\in\R^d : r_{\equiv}(\theta)\in B\}$ denotes the preimage of $B$ under $r_{\equiv}$.

A posterior disintegration over the equivalence classes is a representation
\begin{equation}\label{eq:disintegration}
\pi(A)=\int_{\overline{\Theta}}w_\pi(\bar{\theta},A)\,\bar\pi(\D\bar{\theta}),
 \qquad A\in\mathcal B(\R^d),
\end{equation}
where $w_\pi$ is a Markov transition kernel from $\bar{\Theta}$ to $\R^d$  satisfying
$$
 w_\pi\bigl(\bar{\theta},r_{\equiv}^{-1}(\bar{\theta})\bigr)=1
 \qquad\text{for }\bar\pi\text{-almost every }\bar{\theta}.
$$
We call $w_\pi$ the posterior modulation factor, and use the shorthand notation~$\pi=\bar\pi w_\pi$~to~emphasize that~$\pi$~is~obtained by combining $\bar\pi$ and $w_\pi$ as in \eqref{eq:disintegration}. 
\end{definition}

In Definition~\ref{def:posterior-disintegration}, the marginal $\bar\pi$ describes how posterior probability is distributed across~the different equivalence classes, while $w_\pi$ determines how the probability assigned to each class is allocated among its elements. As is usual for regular conditional distributions, this posterior modulation factor is determined only $\bar\pi$-almost surely.  

While general, representation \eqref{eq:disintegration} alone does not ensure the computational tractability~of $w_\pi$. As anticipated within Section~\ref{sec_1}, a practical requirement for the approximation schemes developed in the remainder of the article is that the selected $\equiv$ makes $w_\pi$ evaluable at a low computational cost and allows direct simulation from it, while no analogous requirement~is imposed on $\bar\pi$. Section~\ref{sec_22} clarifies that relevant choices of $\equiv$ satisfy these requirements,~either exactly or up to low-dimensional numerical integration.

\vspace{2pt}

\subsection{\Large 2.2 Examples of modulation factors}\label{sec_22}

\begin{example}[Finite symmetry classes]\label{ex:finite}
Let $\mathcal G$ be a finite group of measurable bijections of $\R^d$, which are Lebesgue-measure-preserving. Define the equivalence relation $\equiv$ by setting $\theta \equiv T(\theta)$ for all $\theta \in \R^d$ and $T \in \mathcal G$. For every equivalence class $\bar \theta \in \overline{\Theta}$ and every $\theta\in\bar\theta$, the posterior modulation factor is
\begin{equation}\label{eq:finite-conditional}
 w_\pi(\bar{\theta},\theta)=
 \frac{\widetilde\pi( \theta)}{\sum_{\theta' \in \bar{\theta}}\widetilde \pi(\theta')},
\end{equation}
in which the intractable normalizing constant $Z_\pi$ cancels, while $\widetilde\pi( \theta)$ is directly evaluable as the product between prior and likelihood. Recall that \eqref{eq:finite-conditional} is based on the transformations~in~$\mathcal G$ preserving Lebesgue measure. For general bijections, the Jacobians of each $T \in \mathcal{G}$~would~appear in \eqref{eq:finite-conditional}.~Finally,~note that if $\bar\pi$-almost every equivalence class contains $K$ distinct points, evaluating the posterior modulation factor of a class requires $K$ evaluations of $\widetilde\pi$.
\end{example}

Depending on the choice of $\mathcal{G}$, different posterior disintegrations can be obtained from the general framework presented in Example~\ref{ex:finite}. Taking $\mathcal{G}$ to contain the identity and the central reflection about a generic point $\hat \theta \in\R^d$ gives $[\theta]_{\equiv}=\{\theta,2\hat\theta-\theta\}$ for any $\theta \neq \hat \theta$ and $[\hat \theta]_{\equiv}=\{\hat\theta\}$. The posterior modulation factor is then
\begin{equation}\label{eq:pair-conditional}
 w_\pi(\bar{\theta},\theta)=
 \frac{\widetilde\pi(\theta)}{\widetilde\pi(\theta)+\widetilde\pi(2 \hat{\theta}-\theta)}, \qquad  \theta \in \bar{\theta} .
\end{equation}
More generally, let $G_1,\ldots,G_L$ be a partition of the coordinate indices $\{1,\dots,d\}$, and let $\theta_{G_l}$ denote the subvector of $\theta$ with indices in $G_l$. The group generated by the reflections of the blocks $\theta_{G_l}$ about $\hat{\theta}_{G_l}$ yields the equivalence classes
\begin{equation}\label{eq:block-class}
 [\theta]_{\equiv}=\{\theta':\theta'_{G_l}\in\{\theta_{G_l},2\hat{\theta}_{G_l}-\theta_{G_l}\},\ l=1,\ldots,L\}.
\end{equation}
With $L$ blocks, almost every class contains $2^L$ points. Special cases include single-coordinate blocks, which give classes of $2^d$ points, and a single block, $L=1$, which recovers the central reflection in \eqref{eq:pair-conditional}. Constructions based on general finite groups have been studied~in~the literature and underlie the theory of flexible parametric distributions, such as skew-symmetric \citep{azzalini2003distributions, ma2004flexible} and symmetry-modulated distributions \citep{jupp2016general} (recall that, under the classes discussed within Example~\ref{ex:finite}, the marginal is defined as $\bar\pi(\bar\theta)=\sum\nolimits_{\theta\in\bar\theta}\pi(\theta)$ for $\bar\theta\in\overline{\Theta}$). However, these families have been originally introduced in order to increase the modeling flexibility of a prespecified parametric distribution, rather than to derive improved deterministic approximations through a scheme that isolates specific aspects of a target posterior.

While disintegrations based on finite groups yield posterior modulation factors available in closed form, computationally tractable disintegrations of $\pi$ can also be defined with respect to continuous equivalence classes. Two relevant examples are given below.
\begin{example}[Parallel affine subspaces]\label{ex:affine}
Consider a matrix $V\in\R^{d\times k}$ \smash{with orthonormal~columns} and  a fixed  $\hat\theta\in\R^d$. Moreover, let $D=I_d-VV^{\top}$, and define $\theta\equiv\theta'$ if $D(\theta-\hat\theta)=D(\theta'-\hat\theta)$, so that the equivalence class
$$
 [\theta]_{\equiv}=\{\hat\theta+D(\theta-\hat\theta)+Vr:\ r\in\R^k\},
$$
corresponds to parallel $k$-dimensional affine subspaces. Then
\begin{equation}\label{eq:affine-conditional}
 w_\pi(\bar\theta,\theta)
 =
 \frac{
 \widetilde\pi(\theta)
 }
 {
  \int_{\R^k}
  \widetilde\pi\big(\hat\theta+D(\theta'-\hat\theta)+Vs\big)
  \,\D s
 },
 \qquad \theta,\theta'\in\bar\theta,
\end{equation}
where $w_\pi(\bar\theta,\cdot)$ is a density with respect to $k$-dimensional Lebesgue measure on $\bar\theta$.
Unlike in Example~\ref{ex:finite}, the normalizing constant of $w_\pi(\bar\theta,\cdot)$ is in general not available~in~closed~form.~However, if $k$ is small, it can be approximated with standard numerical techniques.
\end{example}
\begin{example}[Lines passing through a common centre]\label{ex:radial}
Consider the fixed point $\hat\theta\in\R^d$ and define $\theta\equiv\theta'$ if $\theta'-\hat\theta=t(\theta-\hat\theta)$ for some $t\in\R\setminus\{0\}$, so that
$$
 [\theta]_{\equiv}=\{\hat\theta+t(\theta-\hat\theta):\ t\in\R\setminus\{0\}\},
$$
for $\theta\neq\hat\theta$, and $[\hat\theta]_{\equiv}=\{\hat\theta\}$. The equivalence classes are therefore lines passing through $\hat\theta$, with $\hat\theta$ removed. Then, writing $v=(\theta'-\hat\theta)/\|\theta'-\hat\theta\|$ with $\theta'\in\bar\theta$, the posterior modulation~factor~is
\begin{equation}\label{eq:radial-conditional}
 w_\pi(\bar\theta,\theta)
 =
 \frac{\widetilde\pi(\theta)\,\|\theta-\hat\theta\|^{d-1}}
 {\int_{\R}\widetilde\pi(\hat\theta+r v)\,|r|^{d-1}\,\D r},
 \qquad \theta\in\bar\theta,
\end{equation}
where $w_\pi(\bar\theta,\cdot)$ is a density with respect to one-dimensional Lebesgue measure on $\bar\theta$, and the factor $\|\theta-\hat\theta\|^{d-1}$ arises from the change to polar coordinates about $\hat\theta$.
\smash{As in Example~\ref{ex:affine}~with} $k=1$, the normalizing constant of $w_\pi(\bar\theta,\cdot)$ is a one-dimensional integral and can be computed with numerical techniques. 
\end{example}
The decompositions presented in Examples~\ref{ex:finite}, \ref{ex:affine} and \ref{ex:radial} capture different aspects~of~the~target posterior. Under the special cases discussed after Example~\ref{ex:finite}, each class consists~of~a~point and its reflections about $\hat\theta$, so that the posterior modulation factor captures the asymmetry of $\pi$ around $\hat\theta$. \smash{In Examples~\ref{ex:affine} and \ref{ex:radial}, each class is a continuum of points, so that the posterior} modulation factor also captures the spread of $\pi$ along the directions in $V$ or in the distance from $\hat\theta$. This, at the higher cost of replacing sums over the elements of each class with integrals. The choice of $\equiv$ should therefore be guided both by the features of $\pi$ that the posterior modulation factor is meant to capture and by the cost of evaluating  it.
\vspace{14pt}

\section{\Large 3. Posterior-Modulated Approximations}\label{sec_3}

\vspace{5pt}
\subsection{\Large 3.1 Construction}\label{sec_31}

Let $q$ be an already-available deterministic approximation of $\pi$ and denote with $\equiv$ a prespecified equivalence relation. Our goal is to leverage the posterior decomposition derived~in Section~\ref{sec_2}  to obtain an improved characterization of $\pi$ through a direct perturbation of $q$. To this end, notice that by applying Definition~\ref{def:posterior-disintegration} to $q$ under $\equiv$ gives
\begin{equation}
\label{eq:q-disintegration}
q(A)
=
\int_{\overline{\Theta}}
w_q(\bar\theta,A)\,
\bar q(\D\bar\theta),
\qquad 
A\in\mathcal B(\R^d),
\end{equation}
where $\bar q(B)=q(r_{\equiv}^{-1}(B))$, $B\in\mathcal B(\overline{\Theta})$, is the marginal of $q$ on the equivalence classes and $w_q$ denotes its modulation factor, so that $q=\bar q w_q$. Combining~\eqref{eq:q-disintegration} with the posterior disintegration $\pi=\bar\pi w_\pi$ in \eqref{eq:disintegration}, suggests that the discrepancy between $\pi$ and $q$ has two distinct sources. The first is the difference between the marginals $\bar\pi$ and $\bar q$, whereas the second corresponds to the gap  between the two modulation factors $w_\pi(\bar\theta,\cdot)$ and $w_q(\bar\theta,\cdot)$. To formalize this idea, consider the Kullback--Leibler divergence \citep{kullback1951information} between $\pi$ and $q$, $\mathrm{KL}(\pi\Vert q) =$ \smash{$- \int \log((\D q/\D \pi)(\theta))\pi(\D \theta)$, where $(\D q/\D \pi)(\theta)$ denotes the Radon--Nikodym derivative of the} \\ approximation $q$ with respect to $\pi$. Then, direct application of the chain~rule~for~the~Kullback--Leibler (KL) divergence shows that 
\begin{equation}\label{eq:kl-chain}
 \mathrm{KL}(\pi\Vert q)=\mathrm{KL}(\bar\pi\Vert\bar q)
 +\int_{\overline{\Theta}}\mathrm{KL}\big(w_\pi(\bar\theta,\cdot)\Vert w_q(\bar\theta,\cdot)\big)\,\bar\pi(\D\bar\theta),
\end{equation}
where the first term depends only~on~the marginals over the equivalence classes,~while~the~second measures the discrepancy between the two modulation factors. Both quantities are nonnegative and vanish, respectively, when $\bar\pi=\bar q$ and  $w_q(\bar\theta,\cdot)=w_\pi(\bar\theta,\cdot)$ for $\bar\pi$-almost~every~$\bar\theta$.~This suggests that a natural solution to reduce $\mathrm{KL}(\pi\Vert q)$, and therefore improve the approximation accuracy of $q$, is to replace either $\bar{q}$ or $w_q$ in $q=\bar q w_q$ with $\bar \pi$ or $w_\pi$, respectively.~As~discussed in Sections~\ref{sec_21}--\ref{sec_22}, $\bar\pi$ often retains the same complexity~of~the~target posterior, whereas $w_\pi$ is  tractable for suitably chosen equivalence relations $\equiv$. These observations suggest that a possible strategy to obtain an improved approximation from $q$, without substantially affecting its tractability, is to remove the error in \eqref{eq:kl-chain} due to the mismatch between the within-class conditional by replacing $w_q$ with $w_\pi$, while retaining the marginal $\bar q$ of the original approximation. This leads to the following definition of posterior-modulated approximation.

\begin{definition}[Posterior-modulated approximation]\label{def:modulated}
\em Consider an equivalence relation $\equiv$,~and let $q = \bar{q} w_{q}$ be a generic approximation of a target posterior distribution $\pi = \bar{\pi} w_{\pi}$,~where~both disintegrations are taken with respect to $\equiv$. Then, the posterior-modulated approximation $q_{\equiv}$ arising from the perturbation of $q$~is defined as
\begin{equation}\label{eq:modulated}
 q_{\equiv}(A)=\int_{\overline{\Theta}}w_\pi(\bar\theta,A)\,\bar q(\D\bar\theta),\qquad A\in\mathcal B(\R^d).
\end{equation}
As in Definition~\ref{def:posterior-disintegration}, also in this case we use the shorthand notation $ q_{\equiv}=\bar{q}w_\pi$.
\end{definition}

Throughout, we assume that $\pi$ and $q$ are mutually absolutely continuous, as it~is~the~case when both have strictly positive densities on $\R^d$. Then $\bar q$ is absolutely continuous with respect to $\bar\pi$, so that \eqref{eq:modulated} does not depend on the version of $w_\pi$, and $q_{\equiv}$ is a probability measure on $\R^d$ with marginal $\bar q$ over the equivalence classes and modulation factor $w_\pi$, see Lemma~\ref{lem:modulated}~in the Supplementary Material. As a consequence, the second term on the right-hand side~of~\eqref{eq:kl-chain} vanishes~when $q$ is replaced by $q_{\equiv}$, which gives
\begin{equation}\label{eq:kl-improvement}
 \mathrm{KL}(\pi\Vert q_{\equiv})=\mathrm{KL}(\bar\pi\Vert\bar q)\leq\mathrm{KL}(\pi\Vert q).
\end{equation}
This result confirms that the proposed $q_{\equiv}$ is never a worse approximation of $\pi$ than $q$~in Kullback--Leibler divergence, thereby providing theoretical support for the desired improved accuracy in finite samples. Furthermore,  \eqref{eq:kl-improvement} clarifies that the error of $q_{\equiv}$ is entirely due to its marginal over the equivalence classes, which coincides with that of $q$. Section~\ref{sec_321} shows that \eqref{eq:kl-improvement} holds not only under the KL divergence, but rather applies to  any $f$-divergence~\citep[see, e.g.,][]{csiszar1963informationstheoretische,ali1966general}.

Before turning to the theoretical properties of $q_{\equiv}$ discussed in Section~\ref{sec_32}, let us illustrate the form taken by the approximation in \eqref{eq:modulated} under the finite-group setting of Example~\ref{ex:finite},~where the density of $q_{\equiv}$ is available in closed form. In this case, as shown within Lemma~\ref{lem:finite} in the Supplementary Material, $q_{\equiv}$ has Lebesgue density
\begin{equation}\label{eq:finite-density}
 q_{\equiv}(\theta)=
 \Big[\sum\nolimits_{\theta'\in[\theta]_{\equiv}}q(\theta')\Big]
 \frac{\widetilde\pi(\theta)}{\sum_{\theta'\in[\theta]_{\equiv}}\widetilde\pi(\theta')}.
\end{equation}
Moreover, if $q$ is constant within classes of $K$ points, \eqref{eq:finite-density} reduces to
\begin{equation} \label{eq:finite-density-unif}
   q_{\equiv}(\theta)=Kq(\theta)\frac{\widetilde\pi(\theta)}{\sum_{\theta'\in[\theta]_{\equiv}}\widetilde\pi(\theta')}.
\end{equation}
At least two recently proposed deterministic approximations can be seen as a special case of \eqref{eq:finite-density-unif}, namely the skew-symmetric approximation of \citet{pozza2026skew} and its $K$-component extension in \citet{chen2026generalized}. The former requires $q$ to be symmetric about a point $\hat\theta$ and then uses the two-point classes $\{\theta,2\hat\theta-\theta\}$ induced~by~the~central reflection relation, while the latter generalizes this construction to $K$-component perturbations, still under invariance constraints on $q$. Besides allowing for substantially more general equivalence classes,~and~hence a much broader family of approximations, \eqref{eq:modulated} imposes no symmetry requirements on $q$, thereby applying to generic approximating~densities,~well~beyond~those~displaying~specific~symmetries. 
\vspace{20pt}

\subsection{\Large 3.2 Theoretical guarantees}\label{sec_32}

\vspace{7pt}
\subsubsection{\large 3.2.1 Non-asymptotic properties}\label{sec_321}

The posterior-modulated approximation derived in Section~\ref{sec_31} rests on the observation that matching the conditional distribution of $\pi$ within each equivalence class with that~of~$q$~should yield an improved overall approximation $q_{\equiv}$.  When the accuracy is measured~by~the~KL~divergence, this intuition is confirmed by \eqref{eq:kl-improvement}, which shows that $q_{\equiv}$ is never a worse approximation than $q$ in this sense. In the following we generalize this result by showing~that the same conclusion holds under every $f$-divergence \citep[see, e.g.,][]{csiszar1963informationstheoretische,ali1966general},~and~by studying the role of the choice of $\equiv$ in this improvement.

Let $f:(0,\infty)\to\R$ be a convex function with $f(1)=0$. The $f$-divergence between~$\pi$~and~$q$ associated with $f$ is defined as
\begin{equation*}
    D_f( \pi \Vert  q)=\int f\Big(\frac{\D \pi}{\D q}(\theta)\Big)\, q(\D \theta). 
\end{equation*}
For suitable choices of $f$, this class includes many divergences of practical interest, such as the KL and reverse KL divergences \citep{kullback1951information}, the total variation distance, the $\alpha$-divergences \citep{cichocki2010families}, the Hellinger and Le Cam divergences. Controlling the Le Cam divergence also controls the expected misclassification rate recently considered~by \citet{adrian2026predictive}, since the former equals one minus twice the latter.

General $f$-divergences do not admit a chain rule as simple as \eqref{eq:kl-chain}, but can still be decomposed into a marginal term and a within-class term. For compactness, let $\rho(\theta)=(\D\pi/\D q)(\theta)$ and, for each equivalence class $\bar\theta$, let
$
a(\bar\theta)=\int_{\R^d}\rho(\theta)\,w_q(\bar\theta,\D\theta)
$
denote the average of $\rho$ within $\bar\theta$ under the modulation factor of $q$. Lemma~\ref{lem:f-chain} in the Supplementary Material~shows~that 
\begin{equation}\label{eq:f-chain}
 D_f(\pi\Vert q)=D_f(\bar\pi\Vert\bar q)+\int_{\overline{\Theta}}J_f(\bar\theta)\,\bar q(\D\bar\theta),
\end{equation}
where $J_f(\bar\theta)=\int_{\R^d}f(\rho(\theta))\,w_q(\bar\theta,\D\theta)-f\big(a(\bar\theta)\big)$. The term $J_f(\bar\theta)$ is the Jensen gap of $f$ within the class $\bar\theta$, and hence is  nonnegative by Jensen's inequality. Moreover, $J_f(\bar\theta)=0$ whenever $w_q(\bar\theta,\cdot)=w_\pi(\bar\theta,\cdot)$. For the KL divergence, $J_f(\bar\theta)=a(\bar\theta)\,\mathrm{KL}\big(w_\pi(\bar\theta,\cdot)\Vert w_q(\bar\theta,\cdot)\big)$,~and~therefore \eqref{eq:f-chain}~reduces to \eqref{eq:kl-chain}.

\begin{theorem}[Improvement and optimality]\label{thm:improvement}
Let $q_{\equiv}$ be as in \eqref{eq:modulated}. Then, for any $f$-divergence,
\begin{align}
 D_f(\pi\Vert q_{\equiv})&=D_f(\bar\pi\Vert\bar q)\leq D_f(\pi\Vert q),\label{eq:f-forward}\\
 D_f(q_{\equiv}\Vert\pi)&=D_f(\bar q\Vert\bar\pi)\leq D_f(q\Vert\pi).\label{eq:f-reverse}
\end{align}
Moreover, for every probability measure $q_*$ on $\R^d$ that is mutually absolutely continuous with $\pi$ and has marginal $\bar q$ over the equivalence classes,
\begin{equation}\label{eq:optimality}
 D_f(\pi\Vert q_{\equiv})\leq D_f(\pi\Vert q_*),\qquad
 D_f(q_{\equiv}\Vert\pi)\leq D_f(q_*\Vert\pi).
\end{equation}
\end{theorem}
\vspace{20pt}

Theorem~\ref{thm:improvement} has two important implications. First, \eqref{eq:f-forward} and \eqref{eq:f-reverse} show that, whatever the equivalence relation, $q_{\equiv}$ is never a worse approximation of $\pi$ than $q$ under any $f$-divergence. The correction of $q$ yielding $q_{\equiv}$ removes the error in approximating the conditional posterior within classes and what remains is exactly the divergence between the marginals over these classes. Second, \eqref{eq:optimality} shows that, once $\equiv$ is fixed, $w_\pi$ is the optimal modulation factor among those that retain $\bar q$. These results hold for any $\pi$, $q$, dimension $d$ and sample size $n$.

Although central to our theoretical analysis, Theorem~\ref{thm:improvement} does not indicate which equivalence classes should be prioritized. In what follows, we investigate this question from both~a finite-sample and asymptotic perspective. A natural starting point is the size of the classes. Since larger classes carry more information about the target, one may expect them to achieve increased accuracy. This intuition is formalized within Theorem~\ref{thm:nesting} in terms of ordering among nested relations.

\begin{theorem}[Nested equivalence classes]\label{thm:nesting}
Let $\equiv_A$ and $\equiv_B$ be equivalence relations satisfying the assumptions of Section~\ref{sec_21}, with quotient spaces $\overline{\Theta}_A$ and $\overline{\Theta}_B$, such that $[\theta]_{\equiv_A}\subseteq[\theta]_{\equiv_B}$~for every $\theta\in\R^d$ and the induced map $s:\overline{\Theta}_A\to\overline{\Theta}_B$, \smash{$s([\theta]_{\equiv_A})=[\theta]_{\equiv_B}$, is measurable.~Let~$q_{\equiv_A}$} and $q_{\equiv_B}$ be the posterior-modulated perturbations of the same $q$. Then, 
\begin{equation}\label{eq:nesting}
 D_f(\pi\Vert q_{\equiv_B})\leq D_f(\pi\Vert q_{\equiv_A}),\qquad
 D_f(q_{\equiv_B}\Vert\pi)\leq D_f(q_{\equiv_A}\Vert\pi),
\end{equation}
for any $f$-divergence and posterior $\pi$.
\end{theorem}

Among nested relations, the larger one is therefore preferable in terms of accuracy.~At~one end of this ordering are the singleton classes $[\theta]_{\equiv} = \{\theta\}$, which give $q_{\equiv}=q$, while~at~the~other there is the single class $\R^d$, which gives $q_{\equiv}=\pi$ but amounts to solving the original posterior problem. Intermediate choices trade accuracy against computational cost, since evaluating and sampling from $w_\pi$ becomes more expensive as the complexity of the classes grows.~For finite classes, this cost is determined by the number of target evaluations, while for continuous classes it is that of integrating the target over each class. 

\fontsize{12}{20}\selectfont

\vspace{7pt}
\subsubsection{\large 3.2.2 Asymptotic properties}\label{sec_322}

Besides establishing a natural ordering among nested equivalence relations, Theorem~\ref{thm:nesting} also allows to quantify the asymptotic accuracy of $q_\equiv$ in the common setting where~$\pi$~is~the~posterior distribution of a regular parametric model and the equivalence classes induced by the chosen $\equiv$ contain those arising from the central reflection discussed in Section~\ref{sec_22}. 

More specifically, consider a posterior $\pi_n(\theta)\propto p(\theta)L_n(\theta)$, where $p$ is a prior density~and~let $L_n(\theta)=\prod_{i=1}^n p(y_i\mid\theta)$ denote the likelihood of $n$ observations with true joint law $P_0^n$, which need not belong to the assumed model. In this framework, a popular approximation of $\pi_n$~is the Gaussian from the Laplace~method \citep[][Ch.~13]{gelman1995bayesian}, defined as
\begin{equation}\label{eq:laplace}
 q^{\mathrm{lap,n}}(\theta)=\phi_d(\theta;\hat\theta_n,\Sigma_n),\qquad
 \Sigma_n=H_n^{-1},\qquad H_n=-(\partial^{\otimes 2}/\partial^{\otimes 2} \theta)\log\pi_n(\hat\theta_n),
\end{equation}
where $\hat\theta_n$ denotes the posterior mode and $H_n$ is assumed to be positive definite. Besides~being computationally convenient, the Laplace approximation has received renewed~theoretical~attention when used to approximate high-dimensional targets \citep{spokoiny2025accuracy,kasprzak2022good,katsevich2023improved}. Moreover, \citet{pozza2026skew} recently proved~that~a~skew-symmetric adjustment improves the asymptotic accuracy of $ q^{\mathrm{lap,n}}$ by one order~of~magnitude~in~TV distance (see also \citet{durante2023skewed}). \smash{Since, as noted in Section~\ref{sec_31}, the skew-symmetric} approximation of \citet{pozza2026skew} is a special case of the posterior-modulated approximation based on  central reflection, Theorem~\ref{thm:nesting} implies that this gain extends~to~any~posterior-modulated approximation whose equivalence classes contain those of~central~reflection.

Let $\equiv_{S}$ be the equivalence relation induced by the central reflection about $\hat\theta_n$, and denote with $q_{\equiv_{ S}}^{\mathrm{lap,n}}$  the corresponding posterior-modulated perturbation of $q^{\mathrm{lap,n}}$. Proposition~\ref{prop:rates}~shows that a posterior-modulated approximation based on any relation~whose~classes~contain~those of $\equiv_{S}$ improves the asymptotic accuracy of $q^{\mathrm{lap,n}}$ by one order of magnitude.

\vspace{-5pt}
\begin{proposition} \label{prop:rates}
Let $\equiv$ be an equivalence relation such that $\{\theta,2\hat\theta_n-\theta\}\subseteq[\theta]_{\equiv}$ for all $\theta\in\R^d$, and the map $[\theta]_{\equiv_S}\mapsto[\theta]_{\equiv}$ is measurable. Then, under Assumptions~\ref{ass:1}--\ref{ass:5} in the Supplement,
\begin{equation} \label{eq:asymptotic}
 D_{\mathrm{TV}}(\pi_n,q_{\equiv}^{\mathrm{lap,n}})
 =\mathcal{\widetilde O}_{P_0^n}(d^3/n),
\end{equation}
where $\mathcal{\widetilde O}_{P_0^n}$ denotes the order in probability under $P_0^n$ up to polylogarithmic factors. Under~the same assumptions, $D_{\mathrm{TV}}(\pi_n,q^{\mathrm{lap,n}})
 =\mathcal{\widetilde O}_{P_0^n}(d^{3/2}/n^{1/2})$.
\end{proposition}

\fontsize{12}{20.6}\selectfont

For fixed $d$, the bound in \eqref{eq:asymptotic} improves from $n^{-1/2}$ to $n^{-1}$, up to polylogarithmic factors, while, in growing dimension, such a bound is informative when $d^3/n$ tends to zero. Moreover, since the TV distance does not increase under measurable maps, the same rate holds for the distribution of every measurable function of $\theta$, including the marginal distribution of each parameter. Besides its theoretical interest, Proposition~\ref{prop:rates} provides practical guidance for the choice of $\equiv$. When $q$ captures the location and covariance of $\pi$, as the Laplace approximation does under Assumptions~\ref{ass:1}--\ref{ass:5}, equivalence relations whose classes contain those of the central reflection, such as the ones in Section~\ref{sec_22}, are natural candidates to improve the accuracy~of~$q$.

\vspace{5pt}
\subsection{\Large 3.3 Stochastic representation and Monte Carlo inference}\label{sec_33}

Inference under the posterior-modulated approximation $q_{\equiv}$  requires calculation of its functionals, such as moments or quantiles. Except for specific choices~of~$q$,~$\pi$~and $\equiv$, these~are~not available in closed form, but can be computed via Monte Carlo by leveraging a direct i.i.d. sampling scheme from  $q_{\equiv}$ that relies on its decomposition in Definition~\ref{def:modulated}. More specifically, let  $\theta'$~be~a sample from $q$ and, given such a sample, consider a draw $\theta$ from the conditional $w_\pi([\theta']_{\equiv},\cdot)$. Then, the resulting $\theta$ is distributed according to $q_{\equiv}$, since, for every $A\in\mathcal B(\R^d)$,
$$
 \mathrm{Pr}(\theta\in A)=
 \int_{\R^d}w_\pi([\theta']_{\equiv},A) q(\D \theta')
 =\int_{\overline{\Theta}}w_\pi(\bar\theta,A)\,\bar q(\D\bar\theta)=q_{\equiv}(A),
$$
where the second equality holds because $w_\pi([\theta']_{\equiv},A)$ depends on $\theta'$ only via~its~class,~whose law under $q$ is $\bar q$. Therefore, i.i.d. samples $\theta^{(1)}, \ldots, \theta^{(M)}$ from $q_{\equiv}$ can be obtained by repeating the two steps $\theta'^{(m)} \sim q$ and $\theta^{(m)} \sim w_\pi([\theta'^{(m)}]_{\equiv},\cdot)$, independently~for~every~$m=1, \ldots, M$, where $M$ is the total number of required samples. Such~a scheme highlights~that~tractable inference under $q_{\equiv}$ is achievable whenever $q$ and $w_\pi$ admit direct sampling,~as~is~the~case for commonly employed approximations $q$ (e.g., Gaussians),~and~the~finite~symmetry~classes~discussed in Section~\ref{sec_22}, respectively. 

\begin{algorithm}[t]
\fontsize{10.5}{12}\selectfont
\caption{\fontsize{10.5}{15}\selectfont i.i.d. sampler from $q_\equiv$ and Monte Carlo inference}\label{alg:direct}
\vspace{5pt}
\textbf{Input:} $M \in \N$, a sampler for $q$, an equivalence relation $\equiv$ with posterior modulation factor $w_\pi$, and a function $g\,:\,\R^d \to \R$.\par\smallskip
For $m=1,\ldots,M$, independently:
\begin{enumerate}
\item Draw $\theta'^{(m)}\sim q$.
\item Draw $\theta^{(m)}\sim w_\pi([\theta'^{(m)}]_{\equiv},\cdot)$.
\end{enumerate}
\textbf{Output:} $\theta^{(1)},\ldots,\theta^{(M)}\iid q_{\equiv}$ and $\widehat g_M^{\mathrm{MC}}=M^{-1}\sum_{m=1}^M g(\theta^{(m)})$.
\vspace{5pt}
\end{algorithm}

\begin{algorithm}[b!]
\fontsize{10.5}{12}\selectfont
\caption{\fontsize{10.5}{12}\selectfont Rao--Blackwellized Monte Carlo inference}\label{alg:rb}
\vspace{5pt}
\textbf{Input:} $M \in \N$, a sampler for $q$, an equivalence relation $\equiv$ with posterior modulation factor $w_\pi$, and a function $g\,:\,\R^d \to \R$ such that $\mu^{\mathrm{RB}}_g$ in \eqref{eq:conditional-functional} can be computed exactly.\par\smallskip
For $m=1,\ldots,M$, independently:
\begin{enumerate}
\item Draw $\theta'^{(m)}\sim q$.
\item Compute $\mu^{\mathrm{RB}}_g([\theta'^{(m)}]_{\equiv})=\int_{\R^d} g(\theta)\,w_\pi([\theta'^{(m)}]_{\equiv},\D\theta)$.
\end{enumerate}
\textbf{Output:} $\widehat g_M^{\mathrm{RB}}=M^{-1}\sum_{m=1}^M \mu^{\mathrm{RB}}_g([\theta'^{(m)}]_{\equiv})$.
\vspace{5pt}
\end{algorithm}

Algorithm~\ref{alg:direct} summarizes the above sampling routine, which in turn enables Monte Carlo estimation of any functionals of interest $g$ via $\widehat g_M^{\mathrm{MC}}=M^{-1}\sum_{m=1}^M g(\theta^{(m)})$. \smash{Such an  estimator~is} unbiased for $\E_{q_{\equiv}}(g) = \int_{\R^d} g(\theta)\, q_{\equiv}(\D \theta)$ and, for $g$ with a finite second moment under $q_{\equiv}$,~has variance $\operatorname{Var}_{q_{\equiv}}(g)/M$, where $\operatorname{Var}_{q_{\equiv}}(g)=\int_{\R^d}[g(\theta)-\E_{q_{\equiv}}(g)]^2\,q_{\equiv}(\D\theta)$. However, it does not make efficient use of the target evaluations needed to compute $w_\pi$. For example,~if~the~classes are finite and contain $K$ points,  $w_\pi([\theta'^{(m)}]_{\equiv}{,}{\cdot})$ is a discrete probability mass function requiring $K$ evaluations of $\widetilde\pi$. However, in Algorithm~\ref{alg:direct} only a single point of the class is retained,~while the others and the associated conditional probabilities are discarded. A more effective use of these evaluations is given by the Rao--Blackwellized estimator \citep{robert2021rao}
\begin{equation}\label{eq:conditional-functional}
 \widehat g_M^{\mathrm{RB}}=\frac1M\sum\nolimits_{m=1}^M \mu^{\mathrm{RB}}_g([\theta'^{(m)}]_{\equiv}),
 \quad
 \text{where}
 \quad
\mu^{\mathrm{RB}}_g([\theta'^{(m)}]_{\equiv})=\int_{\R^d} g(\theta)\,w_\pi([\theta'^{(m)}]_{\equiv},\D\theta).
\end{equation}
The derivation of the estimator in \eqref{eq:conditional-functional} is summarized in Algorithm~\ref{alg:rb} where, for a finite~class, $\mu^{\mathrm{RB}}_g([\theta'^{(m)}]_{\equiv})$ is the weighted average of $g$ over all~points~of~$[\theta'^{(m)}]_{\equiv}$,~with~weights~given~by~\eqref{eq:finite-conditional}. Such an estimator  is also unbiased for $\E_{q_{\equiv}}(g)$ and, by the law of total variance,~has~never~larger variance than $\widehat g_M^{\mathrm{MC}}$. 
At the same time, since all points of each class and their conditional probabilities must be stored, $\widehat g_M^{\mathrm{RB}}$ requires  more memory than $\widehat g_M^{\mathrm{MC}}$. Moreover,~when~the~correction is employed as a building block within more complex procedures, as in Section~\ref{sec_5},~Rao--Blackwellization is not always straightforward to implement. The preferable estimator thus depends on the inference problem considered.

\vspace{10pt}
\section{\Large 4. Comparison with Classical Sampling-Based Methods}\label{sec_4}
For equivalence classes of finite cardinality, posterior modulation estimates functionals~of~the target posterior by combining a tractable approximation $q$ from which samples can be drawn with pointwise evaluations of the, possibly, unnormalized posterior density at the points of each class. The same mechanism underlies other popular computational methods, such as importance sampling \citep[Ch.~9]{owen2013monte} and Markov chain Monte Carlo \citep{robert2004monte}. This section discusses the similarities, advantages and limitations of posterior modulation~relative to these alternatives. Specifically, Section~\ref{sec_41} compares it with importance~sampling~in terms of a bias-variance trade-off, while Section~\ref{sec_42} provides a direct interpretation of the modulation factor in  terms of Markov transition kernels and discusses its implications.

\vspace{6pt}
\subsection{\Large 4.1 Bias-variance trade-off and comparison with importance sampling}\label{sec_41}
Before comparing posterior modulation with importance sampling (IS), we briefly recall the main features of the latter.
When $\pi$ can be evaluated exactly, the standard IS estimator is
\begin{equation}\label{eq:is}
 \widehat g_M^{\mathrm{IS}}=\frac1M\sum\nolimits_{m=1}^M g(\theta'^{(m)})\,w^{\mathrm{IS}}(\theta'^{(m)}),
 \qquad \mbox{with } \ \ w^{\mathrm{IS}}(\theta'^{(m)})=\frac{\pi(\theta'^{(m)})}{q(\theta'^{(m)})},
\end{equation}
where $\theta'^{(1)},\ldots,\theta'^{(M)}\iid q$. This estimator is unbiased, with variance \smash{$\operatorname{Var}_q(g\,w^{\mathrm{IS}})/M$. However,} since the normalizing constant of $\pi$ is rarely available in practice, it is common to resort~to~the self-normalized version (SIS)
\begin{equation}\label{eq:snis}
 \widehat g_M^{\mathrm{SIS}}=\frac{\sum_{m=1}^M g(\theta'^{(m)})\, w^{\mathrm{IS}}(\theta'^{(m)})}{\sum_{m=1}^M w^{\mathrm{IS}}(\theta'^{(m)})},
\end{equation}
which is invariant to rescalings of $w^{\mathrm{IS}}$, and can therefore be computed by replacing $\pi$~with~$\widetilde\pi$. The estimator $\widehat g_M^{\mathrm{SIS}}$ is  generally biased for every fixed $M$, but its bias vanishes as $M\to\infty$.

In practical implementations, the performance of both $\widehat g_M^{\mathrm{IS}}$ and $\widehat g_M^{\mathrm{SIS}}$   deteriorates rapidly when  $q$ progressively depart from $\pi$, thereby requiring a careful choice of the proposal~\citep{chatterjee2018sample}. This is particularly important within high-dimensional problems, where the variance of the two estimators may grow exponentially with $d$ \citep[][Ch.~9]{owen2013monte}. To mitigate these limitations, the estimators in \eqref{eq:is} and \eqref{eq:snis} have been extended in several directions, for instance by combining multiple proposals, such as in mixture and multiple~importance sampling, or by incorporating variance reduction techniques via antithetic sampling or control variates \citep[][Ch.~8--9]{owen2013monte}. In general, however, these extensions do not remove the intrinsic fragility and possible exponential growth of variance with $d$.

To appreciate the differences between posterior modulation and importance sampling,~consider the classes generated by the action of a finite group $\mathcal{G}$ of $K$ transformations,~as~in~Example~\ref{ex:finite}, so that \smash{$[\theta]_{\equiv}=\{T(\theta), \,T\in\mathcal{G}\}$, and assume that $q(\theta)=q(T(\theta))$~for~any~$T\in\mathcal{G}$.~Here,} the modulation factor can be expressed as 
$
w^{\mathrm{IS}}(T(\theta'^{(m)}))/\sum\nolimits_{T\in\mathcal{G}} w^{\mathrm{IS}}(T(\theta'^{(m)})),
$
and,~hence,~the Rao--Blackwellized~estimator in Algorithm~\ref{alg:rb} is
\begin{equation}\label{eq:rb-pair}
 \widehat g_M^{\mathrm{RB}}=\frac1M\sum\nolimits_{m=1}^M
 \sum\nolimits_{T\in\mathcal{G}}
 g(T(\theta'^{(m)}))\,\frac{w^{\mathrm{IS}}(T(\theta'^{(m)}))}{\sum_{T\in\mathcal{G}} w^{\mathrm{IS}}(T(\theta'^{(m)}))},
\end{equation}
\smash{which requires $K$ evaluations of $\widetilde\pi$ and $g$ per draw from $q$. At the same cost, the importance} sampling estimators in \eqref{eq:is} and \eqref{eq:snis} can be modified to use all  points $T(\theta'^{(m)})$,~$T\in\mathcal{G}$,~of~each class, rather than $\theta'^{(m)}$ alone. This gives
\begin{equation}\label{eq:cis}
 \widehat g_M^{\mathrm{C\text{-}IS}}=\frac1{KM}\sum\nolimits_{m=1}^M\sum\nolimits_{T\in\mathcal{G}}
 g(T(\theta'^{(m)}))\,w^{\mathrm{IS}}(T(\theta'^{(m)})) \qquad \quad
\end{equation}
and
\begin{equation}\label{eq:csnis}
 \widehat g_M^{\mathrm{C\text{-}SIS}}=
 \frac{\sum_{m=1}^M\sum_{T\in\mathcal{G}} g(T(\theta'^{(m)}))\,w^{\mathrm{IS}}(T(\theta'^{(m)}))}
 {\sum_{m=1}^M\sum_{T\in\mathcal{G}} w^{\mathrm{IS}}(T(\theta'^{(m)}))}. \qquad  \qquad \quad \ \
\end{equation}
\begin{remark}[Using $q_{\equiv}$ as importance sampling proposal]
An alternative to \eqref{eq:cis}--\eqref{eq:csnis} with the same number of target evaluations is to use $q_{\equiv}$ as the proposal in \eqref{eq:is}--\eqref{eq:snis}.~Since~$q$~is~invariant under $\mathcal{G}$, the importance weight is
\begin{equation}\label{eq:modulated-is}
 w^{\mathrm{IS}}_{\equiv}(\theta^{(m)})
 =\frac{\pi(\theta^{(m)})}{K\,q(\theta^{(m)})\,w_\pi([\theta^{(m)}]_{\equiv},\theta^{(m)})}
 =\frac{\sum_{T\in\mathcal{G}}\pi\big(T(\theta^{(m)})\big)}{K\,q(\theta^{(m)})}. \qquad \ \
\end{equation}
Averaging the resulting estimators over the selection of each $\theta^{(m)}$ within its class gives exactly \eqref{eq:cis}--\eqref{eq:csnis}, which are therefore the Rao--Blackwellized versions of \eqref{eq:is}--\eqref{eq:snis}~with~$q_{\equiv}$~as~proposal, and have smaller variance under the same number of evaluations of $\widetilde\pi$.
\end{remark}
\vspace{30pt}

The estimators in \eqref{eq:cis} and \eqref{eq:csnis} have a similar structure and the same computational cost as \eqref{eq:rb-pair}. Indeed, both use the same samples and weights evaluations, and differ only in how the weights are constructed. These are not normalized in \eqref{eq:cis}, normalized jointly~across~all $KM$ points in \eqref{eq:csnis}, and normalized separately within each equivalence class in \eqref{eq:rb-pair}. These different  constructions substantially affect the properties of the three estimators. More specifically, $\widehat g_M^{\mathrm{C\text{-}IS}}$ is unbiased, while the bias of $\widehat g_M^{\mathrm{C\text{-}SIS}}$ vanishes as $M$ increases. As for \eqref{eq:is}--\eqref{eq:snis}, however, the variances of both may become exponentially large as $d$ grows, depending on~how close $q$ is to $\pi$. By contrast, $\widehat g_M^{\mathrm{RB}}$ targets $\E_{q_{\equiv}}(g)$, so its bias, $\E_{q_{\equiv}}(g)-\E_\pi(g)$, does not depend on $M$ and does not vanish with $M\to\infty$. On the other hand, the normalization~of~its~weights~separately within each class can lead to a substantially smaller variance.
These considerations imply that, in general, the comparison between $\widehat g_M^{\mathrm{RB}}$ and the importance sampling estimators involves a bias--variance trade-off. This can be formalized by evaluating the performance of the three estimators in terms of mean squared error (MSE), which corresponds to the sum of the squared bias and the variance. Under this criterion, a biased estimator can outperform an unbiased one when its variance is substantially smaller. To assess the variance side of this trade-off, the following result bounds the variance of $\widehat g_M^{\mathrm{RB}}$ for general finite classes.

\begin{theorem}\label{thm:variance}
Let $p,r\in(1,\infty)$ satisfy $1/p+1/r=1$. If $\E_q(|g|^{2p})<\infty$ and $\E_q( [\D q_{\equiv}/\D q ]^r)<\infty$, then
\begin{equation}\label{eq:variance-general}
 \operatorname{Var}(\widehat g_M^{\mathrm{RB}})
 \leq
 \frac{1}{M}\,
 \E_q\big(|g|^{2p}\big)^{1/p}\,
 \E_q([
\D q_{\equiv}/\D q]
 ^r)^{1/r}.
\end{equation}
Moreover, if almost every equivalence class contains $K$ distinct points and $w_q(\bar\theta,\cdot)$ is uniform on $\bar\theta$, then
\begin{equation}\label{eq:variance-finite}
 \operatorname{Var}(\widehat g_M^{\mathrm{RB}})
 \leq
 \frac{K^{1-1/r}}{M}\,
 \E_q\big(|g|^{2p}\big)^{1/p},
\end{equation}
where $\widehat g_M^{\mathrm{RB}}$ is defined as in \eqref{eq:conditional-functional}.
\end{theorem}

The first condition in Theorem~\ref{thm:variance} is a mild moment assumption on $g$ under $q$.~The~second requires instead that posterior modulation does not reweight $q$ too strongly since, by \eqref{eq:modulated}~and Lemma~\ref{lem:f-chain}, $(\D q_{\equiv}/\D q)(\theta)$ is the density of $w_\pi([\theta]_{\equiv},\cdot)$ with respect to $w_q([\theta]_{\equiv},\cdot)$.~When~$w_q(\bar\theta,\cdot)$ is uniform on classes of $K$ points, $(\D q_{\equiv}/\D q)(\theta)\leq K$, so that the second condition always holds and \eqref{eq:variance-finite} follows. Although restrictive, such uniformity holds in several settings, including some of those considered in this article, for example when $q$ is Gaussian and the classes~lie~on its contours.

Under the above conditions, Theorem~\ref{thm:variance} bounds the variance of $\widehat g_M^{\mathrm{RB}}$ by quantities~that~depend only on $K$ and on the moments of $g$ under $q$, and hence not directly~on~$d$.~This~is~particularly transparent for bounded functionals. More specifically, if $|g(\theta)|\leq C$ for some $C>0$, then $\operatorname{Var}(\hat g_M^{\mathrm{RB}})\leq C^2/M$ for every $d$, whereas the variance of importance sampling may grow exponentially with $d$ \citep[][Example~9.3]{owen2013monte}. Provided that the bias induced by replacing $\pi$ with $q_{\equiv}$ remains small, posterior modulation can thus offer a more favourable bias-variance trade-off than importance sampling in high-dimensional settings.

\vspace{2pt}
\subsubsection{\large 4.1.1 Illustrative example of the bias--variance trade-off}\label{ex:is_vs_eq}
To showcase the bias-variance trade-off discussed above, we consider a simple illustrative~example that highlights the limitations of importance sampling as $d$ grows~along~with~the~role of the expressiveness of the equivalence classes in the posterior-modulated correction.~The target is the joint distribution of $d$ independent random variables, each distributed as the logarithm of a Gamma  with shape $\alpha=2$ and rate $\beta=2$. Writing~$\theta=(\theta_1,\ldots,\theta_d)$,~the target density is, therefore,
$$
\pi(\theta)=\prod\nolimits_{j=1}^d\frac{\beta^{\alpha}}{\Gamma(\alpha)}\exp\left(\alpha\theta_j-\beta\exp(\theta_j)\right).
$$
Under the above settings, we compare the mean squared error of $\widehat g_M^{\mathrm{C\text{-}SIS}}$ in \eqref{eq:csnis} (C-SIS),~with classes given by the central reflection about $\hat\theta$, against that of $\widehat g_M^{\mathrm{RB}}$ in Algorithm~\ref{alg:rb} under~two equivalence relations. The first (PM-C) is the central reflection, with $w_\pi$ as in \eqref{eq:pair-conditional}, while the second (PM-SC) is the relation generated by the single-coordinate reflections in \eqref{eq:block-class}. In all cases, $q$ is the Laplace approximation \eqref{eq:laplace} and $g(\theta)=\theta_1$. Notice that, from a computational perspective, PM-SC generally requires $2^d$ evaluations per draw, which becomes prohibitive as $d$ grows. This motivates the more efficient schemes developed in Section~\ref{sec_5}, that leverage the Markov chain interpretation of the proposed posterior modulation described within Section~\ref{sec_42}. In this example, however, the components are independent and the correction acts coordinatewise. As a result, the three methods have the same cost, and the mean squared error~of~PM-SC does not depend on $d$. Note also that, for $d=1$, PM-C and PM-SC coincide.

\begin{figure}[t]
    \centering
    \includegraphics[width=0.6\linewidth]{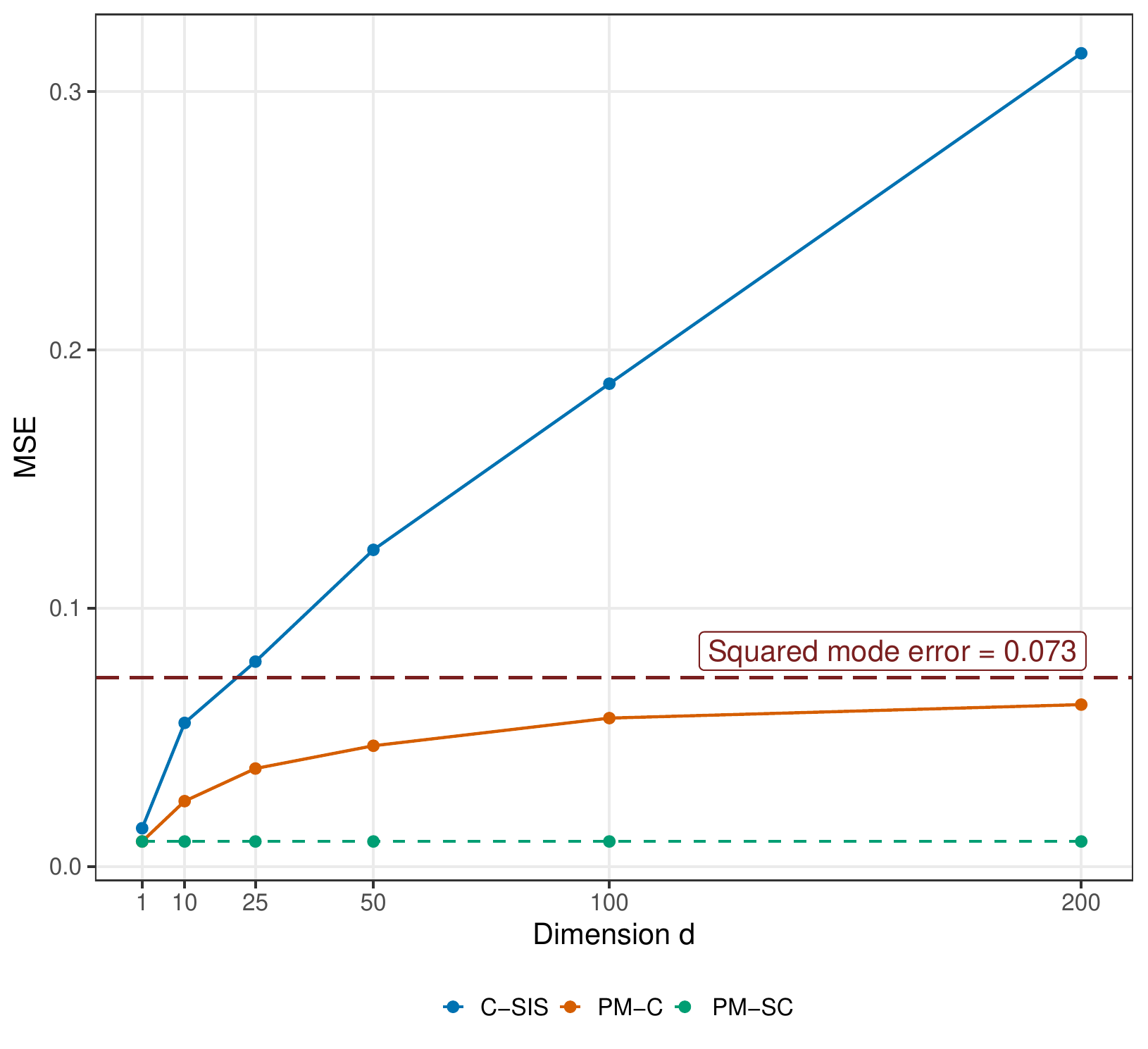}
    \vspace{-9pt}
    \caption{\normalsize Mean squared errors of C-SIS, PM-C and PM-SC in the illustrative example. The dark red line indicates the squared difference between the first coordinate of the mode, $\hat\theta_1$, and $\E_\pi(\theta_1)$.}
    \label{fig:mse}
\end{figure}

Figure~\ref{fig:mse} reports the MSE of the three methods, estimated from $500$ replications~with~$M=100$, for $d\in\{1,10,25,50,100,200\}$. As is clear from the displayed trajectories, the performance of C-SIS deteriorates rapidly with $d$, and the method performs substantially worse than the two solutions based on the proposed posterior modulation. Specifically, PM-SC attains the smallest MSE values, since each coordinate, and in particular $\theta_1$, is corrected~by~its~own reflection, whereas PM-C achieves an intermediate performance while displaying~the~most~interesting behaviour. For small to moderate $d$, the improvement obtained by using $q_{\equiv}$ in place of $q$ is clear. As $d$ increases, however, the weight $w_\pi$ of each pair is affected by all $d$ coordinates, and its dependence on the value of $\theta_1$ becomes progressively weaker. The effect of the correction on $\theta_1$ therefore fades, and for $d=200$ the MSE of PM-C approaches the squared bias of $q$. Unlike that of C-SIS, it nevertheless remains bounded as $d$ grows, in agreement~with Theorem~\ref{thm:variance}, since each class contains $K=2$ points and $q$ is symmetric about $\hat\theta$.

\subsection{\Large 4.2 Representation through Markov transition kernels}\label{sec_42}

The stochastic representation in Section~\ref{sec_33} shows that a draw from \smash{$q_{\equiv}$ can be obtained~by} first sampling $\theta'$ from $q$ and then drawing from the exact posterior conditional on~the~equivalence class $[\theta']_{\equiv}$. Importantly, the second step can be seen as a Gibbs update~within~equivalence classes, so that posterior modulation formally amounts to a single Markov transition applied to a draw from $q$. More specifically, defining the kernel
\begin{equation*}
 P_{\equiv}(\theta,A)=w_\pi([\theta]_{\equiv},A),\qquad \theta\in\R^d,\ A\in\mathcal B(\R^d),
\end{equation*}
we have that $q_{\equiv}=qP_{\equiv}$, namely $q_{\equiv}(A)=\int_{\R^d}P_{\equiv}(\theta',A)\,q(\D\theta')$, and $\pi P_{\equiv}=\pi$. Note~that~$P_{\equiv}$~is a projection kernel (i.e., $P_{\equiv}^2=P_{\equiv}$) since an additional transition leaves the equivalence~class unchanged and redraws from the same posterior conditional. Moreover,~this~kernel~is~also~reversible with respect to $\pi$. Indeed, leveraging the disintegration $\pi=\bar\pi\,w_\pi$ and the fact that $w_\pi(\bar\theta,\cdot)$ is concentrated on the class $\bar\theta$, we have
$$
 \pi(\D\theta)\,P_{\equiv}(\theta,\D\theta')
 =\int_{\overline{\Theta}}w_\pi(\bar\theta,\D\theta)\,w_\pi(\bar\theta,\D\theta')\,\bar\pi(\D\bar\theta),
$$
which is symmetric in $\theta$ and $\theta'$.

These results allow us to establish a relevant connection between posterior modulation~and the broad class of Markov chain Monte Carlo methods. Under this perspective,~the~application of $P_{\equiv}$ is naturally compared with a single transition of algorithms such as random~walk Metropolis \citep{hastings1970monte}, the Metropolis-adjusted Langevin algorithm \citep[MALA;][]{roberts1996exponential} and Hamiltonian Monte Carlo \citep[HMC;][]{neal2011mcmc}. However,~in~our context, $P_{\equiv}$ is applied for a different purpose. Standard kernels typically perform local~moves, guided in MALA and HMC by local derivative information, and are applied repeatedly~so that, by ergodicity, the chain converges to $\pi$. Posterior modulation,~instead, aims at obtaining an improved deterministic approximation by moving $q$ as close as possible to $\pi$ in one transition.~Reflection-based~equivalence classes, such as those of Section~\ref{sec_22}, make this possible by connecting distant points through the global information on location and covariance contained in $q$, without requiring gradients. The price is that a fixed $P_{\equiv}$ is in general not ergodic. Repeating it leaves $q_{\equiv}$ unchanged, since $P_{\equiv}^2=P_{\equiv}$, and functions that are constant on equivalence classes retain their distribution under $q$. 

\begin{remark}\label{rem:markov}
The Markov kernel perspective is also crucial to increase~the~flexibility~and~derive direct extensions of the proposed methodology. In particular, as clarified in Section~\ref{sec_5},~the invariance property  $\pi P_{\equiv}=\pi$ naturally motivates the sequential application~of kernels associated with different equivalence relations to obtain a more expressive modulation that leaves $\pi$ invariant. Each relation can then correct  features of $q$ that are left~unchanged by the others. 
Relatedly, when exact sampling from $w_\pi$ is too expensive, its equivalence classes can be explored through a composition of  cheaper kernels that move within each class and leave $w_\pi(\bar\theta,\cdot)$ invariant. The resulting kernel is still $\pi$-invariant, so it does not~increase~divergence~from~$\pi$. 
\end{remark}

Remark~\ref{rem:markov} also connects posterior modulation with the work of \citet{salimans2015markov},~who combine variational inference and Markov chain Monte Carlo. Their approach applies a fixed number of Markov chain transitions to a draw from an initial approximation, and tunes the parameters of both through a variational objective, so that the distribution of the final draw is as close as possible to $\pi$. Composing the kernels of different equivalence relations~has a related structure, with $q$ as initial approximation and the kernels $P_{\equiv}$ as transitions. Here, the natural quantity to tune is the choice of the equivalence relations. When these are taken from a family indexed by a parameter, this choice reduces to selecting a value of the parameter for each transition. As a consequence, these values can then be tuned exactly as the parameters of the transitions in \citet{salimans2015markov}, as we show in Section~\ref{sec_52}.

\vspace{10pt}

\section{\Large 5. Examples of Practical Implementations}\label{sec_5}

As clarified within Section~\ref{sec_3} (see, e.g., Theorem~\ref{thm:nesting}), larger equivalence classes are expected to provide more accurate approximations. This is essentially because $q_{\equiv}$ maintains the marginal distribution of $q$ over the quotient space, and only corrects $q$ within classes. More expressive equivalence relations therefore allow a wider range of errors in $q$ to be corrected.~Such~gains can be particularly relevant under high-dimensional targets, for which simpler relations may yield only modest improvements over $q$. However, evaluating $w_\pi$ over large classes can be prohibitive. As an example, for the single-coordinate reflections of Section~\ref{sec_22},~each~draw~from $q_{\equiv}$ requires $2^d$ evaluations of $\widetilde\pi$. In addressing this computational issue, the Markov transition kernel interpretation in Section~\ref{sec_42} offers a practical solution. Instead of using a single complex $\equiv$, expressiveness can be achieved by sequentially composing the kernels associated with multiple simple relations. Specifically, given the relations $\equiv_1,\ldots,\equiv_L$,~define recursively
\begin{equation}\label{eq:sequential-law}
q_{\equiv_l}=q_{\equiv_{l-1}}P_{\equiv_l},\quad l=1,\ldots,L,
\end{equation}
with $q_{\equiv_0}=q$, so that $q_{\equiv_1}=qP_{\equiv_1}$. As such, the resulting final approximation $q_{\equiv_L}$ achieves flexibility through a sequence of simple corrections where, at each step, $q_{\equiv_l}$ is the posterior-modulated~perturbation of $q_{\equiv_{l-1}}$ induced by $\equiv_l$. Under Theorem~\ref{thm:improvement},~this~means~that~each~modulation in the sequence improves upon the accuracy of the preceding one, i.e., 
$$
 D_f(\pi\Vert q_{\equiv_l})\leq D_f(\pi\Vert q_{\equiv_{l-1}}),
 \qquad D_f(q_{\equiv_l}\Vert\pi)\leq D_f(q_{\equiv_{l-1}}\Vert\pi),
 \qquad l=1,\ldots,L,
$$
without requiring the relations to be nested. As shown in Algorithm~\ref{alg:sequential}, sampling from $q_{\equiv_L}$ follows directly from a simple extension of Algorithm~\ref{alg:direct}. Notice that, if the classes contain $K$ points, a draw from $q$ can be moved to up to $K^L$ points,~while~each sample from $q_{\equiv_L}$ requires $\mathcal{O}(LK)$ target evaluations. Combining a rich collection of simple relations can therefore yield a flexible approximation at a cost that grows only linearly with $L$.

\begin{algorithm}[b]
\caption{\fontsize{10.5}{12}\selectfont Sequential posterior modulation}\label{alg:sequential}
 \fontsize{10.5}{12}\selectfont
 \vspace{4pt}
\textbf{Input:} $M$, a sampler for $q$, relations $\equiv_1,\ldots,\equiv_L$ whose kernels $P_{\equiv_1},\ldots,P_{\equiv_L}$ can be~sampled~exactly.\\
  \vspace{-8pt}

\noindent For $m=1,\ldots,M$, independently:
  \vspace{-2pt}
\begin{enumerate}
\item Draw $\theta^{(m,0)}\sim q$.
\item For $l=1,\ldots,L$, draw $\theta^{(m,l)}\sim P_{\equiv_l}(\theta^{(m,l-1)},\cdot)$ and at the end of the cycle set $\theta^{(m)}=\theta^{(m,L)}$.
\end{enumerate}
  \vspace{-2pt}
\textbf{Output:} $\theta^{(1)},\ldots,\theta^{(M)}\iid q_{\equiv_L}$.
\end{algorithm}

Any implementation of Algorithm~\ref{alg:sequential} requires the specification of $\equiv_1,\ldots,\equiv_L$. In~the~following, we describe two options for routinely-used Gaussian $q$, where the main source~of~inaccuracy is the skewness of $\pi$ along different directions. Both rely on finite classes, for which $w_\pi$ is available in closed form and can be sampled exactly with a few target evaluations.

\subsection{\Large 5.1 Sequential coordinate modulation}\label{sec_51}
\vspace{-4pt}

Let $q=N_d(\hat\theta,\Sigma)$ be the $d$-variate Gaussian distribution with mean $\hat\theta$ and positive definite covariance matrix $\Sigma$. Approximations of this type are routinely derived under standard~methods \citep[see, e.g,][]{intro_bishop2006, opper2009variational, minka2013expectation} and often serve as building blocks to obtain more refined approximations \citep[e.g.,][]{intro_rue2009,pozza2026skew,intro_hoffman2015,rezende2015variational}, thereby motivating our focus on Gaussian $q$ to showcase the practical implementation of the proposed posterior modulation.

Under the above setting, write $\theta(z)=\hat\theta+Az$, with $AA^\top=\Sigma$, so that $\theta(z)\sim q$ when~$z\sim N_d(0_d,I_d)$. For $l=1,\ldots,d$, let $e_l$ be the $l$-th canonical basis vector of $\R^d$ and consider, in whitened coordinates, the classes
\vspace{-3pt}
\begin{equation}\label{eq:four-class}
 \mathcal C_l(z)=\{z,(I_d-2e_l e_l^\top)z,-(I_d-2e_l e_l^\top)z, -z\},
\end{equation}
where $I_d-2e_l e_l^\top$ reverses the sign of the $l$-th coordinate. Each class thus contains $z$, the point obtained by reversing its $l$-th coordinate, and the opposites of these two points. Their images under $\theta(\cdot)$ define the equivalence relations $\equiv_1,\ldots,\equiv_d$ on $\R^d$, with classes $[\theta(z)]_{\equiv_l}=\theta\big(\mathcal C_l(z)\big)$. Moreover, as for the reflections of Section~\ref{sec_22}, the posterior modulation factor assigns to each point of $[\theta(z)]_{\equiv_l}$ a probability proportional to the value of $\widetilde\pi$ at that point. 

\begin{algorithm}[b]
\caption{ \fontsize{10.5}{12}\selectfont Sequential coordinate modulation}\label{alg:coordinate}
 \fontsize{10.5}{12}\selectfont
 
 \vspace{3pt}
\textbf{Input:} $M \in \N$, $\widetilde\pi$, $\hat\theta$, and $A$ with $AA^\top=\Sigma$.\\

\vspace{-8pt}
For $m=1,\ldots,M$, independently:
\vspace{-3pt}
\begin{enumerate}
\item Draw $z^{(m,0)}\sim N_d(0_d,I_d)$.
\item For $l=1,\ldots,d$, set $z^{(m,l)}=z$, for $z\in\mathcal C_l(z^{(m,l-1)})$, with prob.
$
\widetilde\pi(\hat\theta+Az)/\sum_{z'\in\mathcal C_l(z^{(m,l-1)})}\widetilde\pi(\hat\theta+Az').
$
\vspace{-9pt}
\item Set $\theta^{(m)}=\hat\theta+Az^{(m,d)}$.
\end{enumerate}
\vspace{-3pt}
\textbf{Output:} $\theta^{(1)},\ldots,\theta^{(M)}\iid q_{\equiv_L}$, with $L=d$.
\end{algorithm}
Algorithm~\ref{alg:coordinate} applies  $\equiv_1,\ldots,\equiv_d$ sequentially, and thus corresponds to Algorithm~\ref{alg:sequential}~with~$L=d$. From a computational perspective, the first correction requires four target evaluations,~and each subsequent iteration only two new ones, since the current point and its~global reflection have already been evaluated. Each draw thus requires $2(d+1)$ target evaluations, while it can reach any of the $2^d$ sign configurations of $z^{(m,0)}$, thus providing the sequential counterpart~of the  single-coordinate blocks equivalence class in \eqref{eq:block-class} at linear cost in $d$. 


\subsection{\Large 5.2 Sequential symmetry modulation with variationally-optimized classes}\label{sec_52}
Although its cost grows only linearly with $d$, Algorithm~\ref{alg:coordinate} applies one correction per coordinate, each centered at the mean of $q$, i.e., $\hat\theta$. For high-dimensional targets that are expensive to evaluate, applying $d$ sequential corrections may still be costly, and it is therefore of interest to obtain accurate approximations with \smash{as few corrections as possible. In its full generality,} this question is broad, and in the following we therefore focus on equivalence relations based on reflections. Within this setting, a first observation is that, although the reflections~of~Section~\ref{sec_51} are centered at the mean of $q$, as shown in the examples of Section~\ref{sec_22}, this~is~not~a strict requirement, and there is no particular reason to expect this choice to be optimal.~Thus, in the following we focus on how to choose the centers of the reflections so that each correction is as effective as possible. To this end, reflections along different directions are combined through Algorithm~\ref{alg:sequential}, and the centers are treated as the parameters indexing the corresponding equivalence relations. As anticipated in Section~\ref{sec_42}, these parameters can then be tuned within the Markov chain variational framework of \citet{salimans2015markov}. We first describe the equivalence relations and their parameters, and then the estimation procedure.

Let $\Sigma=\Gamma\Lambda\Gamma^\top$ be the eigen-decomposition of the covariance matrix of $q$, where $\Gamma\in\R^{d\times d}$ is orthogonal and $\Lambda=\mathrm{diag}(\lambda_1,\ldots,\lambda_d)$, and write $\theta(z)=\hat\theta+\Gamma\Lambda^{1/2}z$, so that each coordinate~of $z$ corresponds to a principal direction of $\Sigma$. Under these settings,~we~consider~reflections~acting on groups of these directions. More specifically, let $G_1,\ldots,G_{L}$ be subsets of $\{1,\ldots,d\}$, not necessarily disjoint, with $d_l=|G_l|$. For each $l$, let $c_l\in\R^{d_l}$ be the center of the reflection acting on the coordinates in $G_l$. For $l=1,\ldots,L$, the $l$-th relation is defined by
\begin{equation}\label{eq:reflection}
 [\theta(z)]_{\equiv_l}=\{\theta(z),\theta(s_l(z;c_l))\},\qquad
 s_l(z;c_l)_j=
 \begin{cases}
 2c_{l,j}-z_j,&j\in G_l,\\
 z_j,&j\notin G_l,
 \end{cases}
\end{equation}
for $j=1, \ldots, d$. Therefore, $s_l(z;c_l)$ reflects the coordinates of $z$ in $G_l$ about $c_l$ and leaves~the others unchanged. If $c_l=0_{d_l}$ for every $l$, all reflections are centered at the mean $\hat\theta$ of $q$, as~in Section~\ref{sec_51}.
Algorithm~\ref{alg:adaptive} applies these $L$ relations sequentially, as in Algorithm~\ref{alg:sequential}. Since each class contains two points, one of which has already been evaluated at the previous step, each draw requires $L+1$ target evaluations.

\begin{algorithm}[t]
\caption{ \fontsize{10.5}{12}\selectfont Sequential posterior modulation with optimized reflections}\label{alg:adaptive}
 \fontsize{10.5}{12}\selectfont
\textbf{Input:} $M \in \N $, $\widetilde\pi$, $\hat\theta $, $\Gamma$, $\Lambda$, sets $G_1,\ldots,G_{L}$, and centers $c_1,\ldots,c_{L}$.\\
For $m=1,\ldots,M$, independently:
\vspace{-2pt}
\begin{enumerate}
\item Draw $z^{(m,0)}\sim N_d(0_d,I_d)$.
\item For $l=1,\ldots,L$, set $z^{(m,l)}=z$, for $z\in\{z^{(m,l-1)},s_l(z^{(m,l-1)};c_l)\}$, with probability
\vspace{-5pt}
$$
{\widetilde\pi(\hat\theta+\Gamma\Lambda^{1/2}z)}/[{\widetilde\pi(\hat\theta+\Gamma\Lambda^{1/2}z^{(m,l-1)})+\widetilde\pi\{\hat\theta+\Gamma\Lambda^{1/2}s_l(z^{(m,l-1)};c_l)\}}].
$$
\item Set $\theta^{(m)}=\hat\theta+\Gamma\Lambda^{1/2}z^{(m,L)}$.
\end{enumerate}
\vspace{-2pt}
\textbf{Output:} $\theta^{(1)},\ldots,\theta^{(M)}\iid q_{\equiv_L}$.
\end{algorithm}

Algorithm~\ref{alg:adaptive} takes the centers as given inputs. To estimate them, we exploit the sequential Markov chain variational inference procedure of \citet[][Algorithm~4]{salimans2015markov}, which adds the transitions one at a time and tunes each of them by maximizing its contribution~to the evidence lower bound, with the previous transitions held fixed. The centers $c_1,\ldots,c_L$~are thus estimated sequentially rather than jointly. Let $q_{\equiv_{l-1}}$ be the approximation obtained~after the first $l-1$ corrections, where $q_{\equiv_{0}}=q$, and denote with $P_{\equiv_l}(\theta,\theta';c_l)=w_\pi([\theta]_{\equiv_l},\theta')$ the transition probabilities of the $l$-th correction, whose dependence on $c_l$ is made explicit. For~a current point $\theta=\theta(z)$, let also $\widetilde\theta_l=\theta(s_l(z;c_l))$ be the other element of its class.  Under these settings, the contribution of the $l$-th correction to the evidence lower bound is
\begin{equation}\label{eq:local-elbo}
 \mathcal L_l(c_l)=
 \E_{\theta}[\E_{\theta'\mid\theta}(
 \log[({\widetilde\pi(\theta')r_l(\theta\mid\theta';c_l)})/(
 {\widetilde\pi(\theta)P_{\equiv_l}(\theta,\theta';c_l)})])],
\end{equation}
where $\theta\sim q_{\equiv_{l-1}}$, $(\theta'\mid\theta)\sim P_{\equiv_l}(\theta,\cdot\,;c_l)$, and $r_l(\theta\mid\theta';c_l)$ is an auxiliary inverse model for the state entering the transition given its output. For any choice of $r_l$, the resulting evidence lower bound is valid, and $\mathcal L_l(c_l)$ is maximized when $r_l$ is the exact conditional distribution of the incoming state given the output \citep{salimans2015markov}. Since $P_{\equiv_l}$ depends on~the~incoming state only through its class, which is the same for $\theta$ and $\widetilde\theta_l$, this optimal distribution is
\begin{equation}\label{eq:exact-reverse}
 r_l^*(\theta\mid\theta';c_l)=
{q_{\equiv_{l-1}}(\theta)}/[{q_{\equiv_{l-1}}(\theta)+q_{\equiv_{l-1}}(\widetilde\theta_l)}],
 \qquad \theta'\in\{\theta,\widetilde\theta_l\}.
\end{equation}
Moreover, $\theta$ and $\widetilde\theta_l$ differ only in the sub-vector $z_{G_l}$ of $z$ with indices in $G_l$,~so~that~the~marginal of the remaining coordinates cancels in \eqref{eq:exact-reverse}, and $r_l^*$ depends on $q_{\equiv_{l-1}}$ only through~the conditional density of $z_{G_l}$. This conditional density, however, is in general not available,~since evaluating $q_{\equiv_{l-1}}$ at a point requires a number of evaluations of $\widetilde\pi$ that grows as $2^{l-1}$.

Following \citet{salimans2015markov}, $r_l$ is thus taken as an approximation of $r_l^*$. To this end, we replace the conditional density of $z_{G_l}$ with the Gaussian density $\phi_{d_l}(\cdot\,;\widehat\mu_l,\widehat\sigma_l^2I_{d_l})$, where $\widehat\mu_l$ is the empirical mean of $z_{G_l}$ and $\widehat\sigma_l^2$ the average of the empirical variances of its coordinates, both computed from a sample from $q_{\equiv_{l-1}}$. This gives the following approximation of $r_l^*$
\begin{align}
 \bar r_l(\theta;c_l)
 &=\frac{\phi_{d_l}(z_{G_l};\widehat\mu_l,\widehat\sigma_l^2I_{d_l})}
 {\phi_{d_l}(z_{G_l};\widehat\mu_l,\widehat\sigma_l^2I_{d_l})+
 \phi_{d_l}(2c_l-z_{G_l};\widehat\mu_l,\widehat\sigma_l^2I_{d_l})}\notag\\
 &=(1+\exp[{2}{\widehat\sigma_l^{-2}}
 (c_l-\widehat\mu_l)^\top(z_{G_l}-c_l)])^{-1},\label{eq:gaussian-reverse}
\end{align}
which, similarly to $r_l^*$, does not depend on $\theta'$. The auxiliary inverse model is then defined as $r_l(\theta\mid\theta';c_l)=\bar r_l(\theta;c_l)$ and $r_l(\widetilde\theta_l\mid\theta';c_l)=1-\bar r_l(\theta;c_l)$, for $\theta'\in\{\theta,\widetilde\theta_l\}$.

Using the expressions of $P_{\equiv_l}$ and $r_l$, the inner expectation within \eqref{eq:local-elbo} can be computed~in closed form. More specifically, for $\theta'\in\{\theta,\widetilde\theta_l\}$, 
$$
\log\widetilde\pi(\theta')
-
\log P_{\equiv_l}(\theta,\theta';c_l)
=
\log[\widetilde\pi(\theta)+\widetilde\pi(\widetilde\theta_l)],$$ and $r_l(\theta\mid\theta';c_l)=\bar r_l(\theta;c_l)$ does not depend on $\theta'$. This gives $\mathcal L_l(c_l)=\E_{\theta}( \ell_l(\theta;c_l))$~with~$\theta\sim q_{\equiv_{l-1}}$ and
\begin{equation}\label{eq:elbo-simplified}
 \ell_l(\theta;c_l) 
 =
 \log\bar r_l(\theta;c_l)
 +\log\big(\widetilde\pi(\theta)+\widetilde\pi(\widetilde\theta_l)\big)
 -\log\widetilde\pi(\theta).
\end{equation}
Since $q_{\equiv_{l-1}}$ does not depend on $c_l$, $\nabla_{c_l}\mathcal L_l(c_l)=\E_\theta\big(\nabla_{c_l}\ell_l(\theta;c_l)\big)$. For fixed $\theta$, $\nabla_{c_l}\ell_l(\theta;c_l)$ only involves the derivatives of $\log\bar r_l$ and of $\log\widetilde\pi$ at $\widetilde\theta_l$. The former are available in closed form, while the latter can be obtained analytically or by automatic differentiation \citep{baydin2018automatic}. Moreover, draws from $q_{\equiv_{l-1}}$ are obtained by applying the first $l-1$ corrections~of~Algorithm~\ref{alg:adaptive}, with the centers already estimated. Averaging $\nabla_{c_l}\ell_l$ over such draws thus~gives~an unbiased estimate of $\nabla_{c_l}\mathcal L_l(c_l)$, and $c_l$ can be optimized by stochastic gradient ascent. 

Estimating the centers one after the other in this way, and then running Algorithm~\ref{alg:adaptive} with the estimated values, yields a posterior-modulated approximation in which the centers~of~the reflections are chosen to maximize the evidence lower bound. When $G_l=\{1,\ldots,d\}$ for every $l$, each correction is a global reflection about its own optimized centre, and the construction extends the skew-symmetric correction of \citet{pozza2026skew}, which is recovered with a single reflection and $c_1=0_d$. This case is the one considered in the application of Section~\ref{sec_6}.

\vspace{10pt}
\section{\Large 6. Application to Hierarchical Semiparametric Logistic Regression}\label{sec_6}
We illustrate the performance of the proposed approximation framework on a hierarchical semiparametric logistic regression, recently considered by \citet{pozza2026skew} to assess the accuracy gains achieved by skew-symmetric perturbations of Gaussian approximations. The dataset under analysis is available from the IHDS-II survey, whose focus is to study contraceptive choices among $n=30{,}524$ women in $K=33$ Indian states. Let $y_{ik} \in \{0,1\}$~denote the binary variable indicating contraceptive use for woman $i$ in state $k$, we assume
\begin{equation}\label{eq:model}
 (y_{ik}\mid\psi_{ik})\sim\operatorname{Bernoulli}(\psi_{ik}),\qquad
 \operatorname{logit}(\psi_{ik})=\alpha_k+b(\mathrm{age}_{ik})^\top\gamma+v_{ik}^\top\beta,
\end{equation}
independently across observations, where $\alpha_k$ is a state-specific intercept, $v_{ik}$ contains eight fixed effects corresponding to the binary encoding of the variables education, religion and residence area, while $b(\cdot)$ is a $21$-dimensional B-spline basis with coefficients $\gamma$ for the effect of age. In performing Bayesian inference for the parameters within $\theta=(\beta,\alpha,\gamma) \in \mathbb{R}^{62}$, we consider improper uniform priors for the components of $\beta$, and independent Student-$t$ with three degrees of freedom for both the state-specific intercepts and the components of $\Omega^{-1/2}\gamma$. Following \citet{rigon2019bayesian}, the matrix $\Omega$ is defined to encourage similar coefficients for adjacent basis functions.

\begin{figure}[t]
    \centering
    \includegraphics[width=0.97\linewidth]{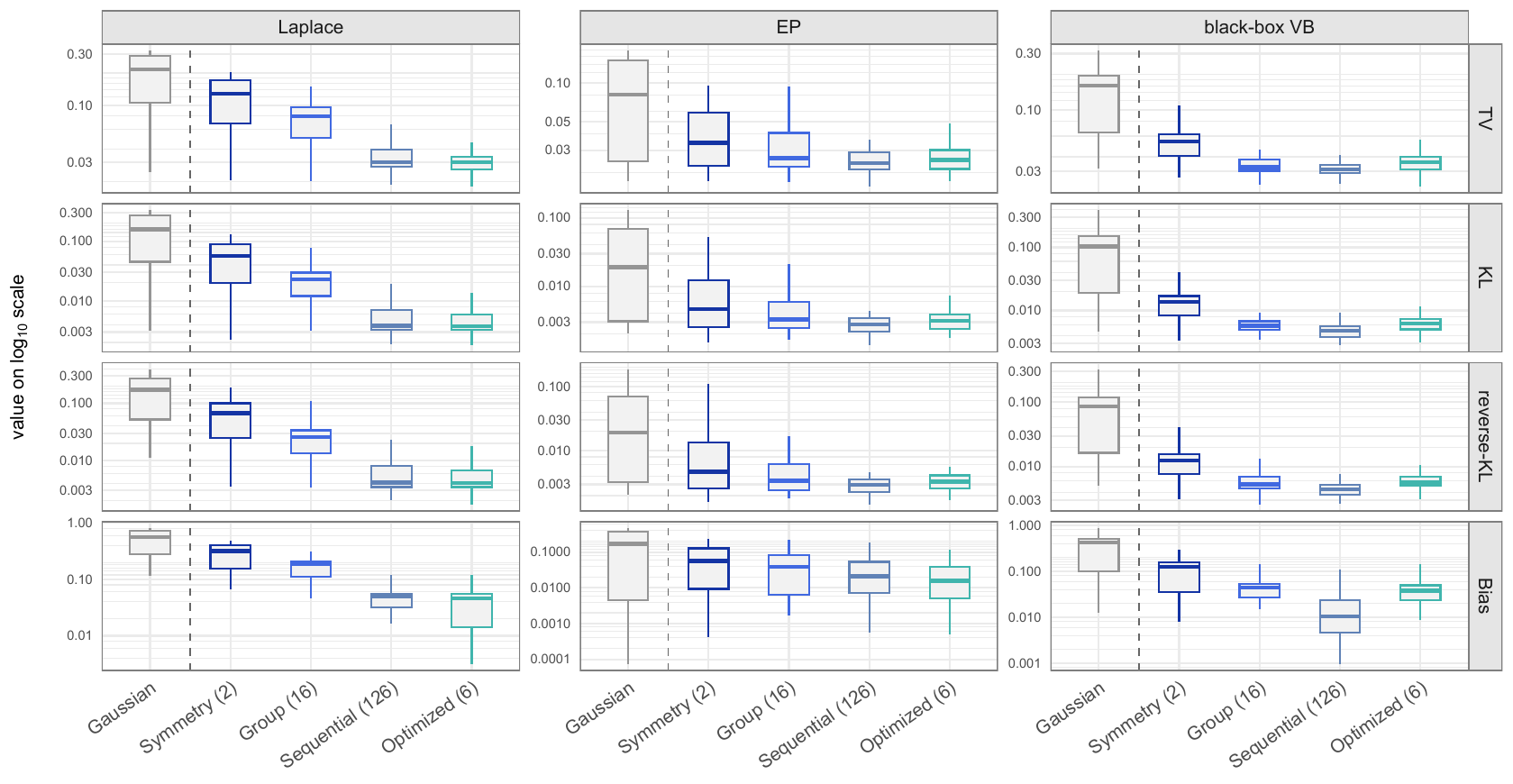}
    \vspace{-15pt}
    \caption{Empirical comparison between the accuracies achieved by three state-of-the-art Gaussian approximations from the Laplace method, EP and black-box VB, and those obtained under different posterior-modulated corrections of these approximations.  For three routinely-employed divergences $\mathcal{D}$ (TV,  KL, reverse-KL) the first three rows display the boxplots of $\mathcal{D}(\pi_{j} \mid \mid \tilde{q}_{j})$, $j=1, \ldots, 62$, where $\tilde{q}_{j}$ is the $j$th marginal of either $q$ (Gaussian) or $q_{\equiv}$ (posterior modulated). The fourth row shows instead the boxplots of the standardized absolute differences between the  approximated and actual posterior means of the $d=62$ parameters. Results are displayed in $\log_{10}$ scale.}
    \label{fig:application}
        \vspace{-10pt}
\end{figure}

Figure~\ref{fig:application} quantifies the accuracy gains achieved by four relevant \smash{instances~of~the~proposed} modulation framework  in approximating the posterior distribution~for the parameters in~$\theta$ under~the~above Bayesian formulation. These solutions are obtained through the perturbation of three~routinely employed Gaussian approximations from the Laplace method \citep[][Ch.~13]{gelman1995bayesian}, EP \citep{minka2013expectation}, and black-box VB \citep{kucukelbir2017automatic}, which serve here~also~as~benchmarks to appreciate the improvements of the proposed~approximation~framework. As clarified within Figure~\ref{fig:application}, the first instance we assess of such a framework corresponds to the central symmetry modulation that yields the skew-symmetric correction of \citet{pozza2026skew} (2 target evaluations per sample), while the second generalizes this idea to the notion of block reflections presented in Section~\ref{sec_22} (16 target evaluations per sample), considering four groups of dimension (17,15,15,15). Conversely, the last two solutions coincide, respectively, with the sequential coordinate modulation outlined in Section~\ref{sec_51} (126 target evaluations per sample), and its scalable variationally-optimized refinement derived~in Section~\ref{sec_52}, setting here $L=5$ and $G_1=\cdots=G_5=\{1,\ldots,d\}$ (6 target evaluations per sample). In  assessing these different alternatives, we focus on the accuracy in approximating the posterior marginals for the 62 parameters, quantified through the total variation distance,  the KL divergence, its reverse version, and the absolute bias in posterior~mean~approximation, standardized by the posterior standard deviation of the corresponding parameter.~These summaries are estimated via Monte Carlo, leveraging as benchmark samples from the target posterior those produced by 4 HMC chains of length $10^4$, from~the~\textsf{R}~package \texttt{rstan}.

\begin{table}[t]
\caption{\normalfont{Empirical comparison between the accuracy achieved by the proposed variationally-optimized modulation~of~the~Gaussian approximations studied in Figure~\ref{fig:application}, and those obtained under HMC and MALA considering the same number of target evaluations per sample. For three routinely-employed divergences $\mathcal{D}$ (TV,  KL, reverse-KL) the first three columns display the median of $\mathcal{D}(\pi_{j} \mid \mid \tilde{q}_{j})$, $j=1, \ldots, 62$, where $\tilde{q}_{j}$ is the approximation of $j$th marginal under each method. The fourth column shows instead the median of the standardized absolute differences between the  approximated and actual posterior means of the $d=62$ parameters. Bold values indicate the best performance for each of the three Gaussian baselines that are perturbed.}}
\label{tab}
\centering
{\fontsize{10pt}{15pt}\selectfont
\begin{tabular}{ll|@{\hspace{9mm}}c@{\hspace{11mm}}c@{\hspace{8mm}}c@{\hspace{8mm}}c}
	\hline
	&& TV & KL & reverse-KL  & Bias  \\ 
	\hline
	Laplace
	& Modulation (Optimized) \quad &  \boldsymbol{$0.030$} &  \boldsymbol{$0.004$} &  \boldsymbol{$0.004$}&  \boldsymbol{$0.046$}  \\  
		\cline{2-6}
	& HMC &  $0.062$ & $0.018$ & $0.016$& $0.104$  \\  
	& MALA &  $0.076$ & $0.019$ & $ 0.019$& $0.179$ \\   \hline
	EP&  Modulation (Optimized) &   \boldsymbol{$0.025$} &  \boldsymbol{$0.003$} &  \boldsymbol{$0.003$}& 	 \boldsymbol{$0.016$}
 \\  \cline{2-6}
	& HMC &  $0.028$ & $0.004$ & $0.004$& $0.052$  \\  
	& MALA &  $0.028$  &  $0.004$ &  $0.004$& $0.051$  \\   \hline
	Black-box VB
	& Modulation (Optimized) &  $0.036$ & $0.006$ & $0.005$& $0.038$  \\  
		\cline{2-6}
	& HMC &   \boldsymbol{$0.023$} &  \boldsymbol{$0.003$} &  \boldsymbol{$0.003$}&  \boldsymbol{$0.022$}  \\  
	& MALA &  $ 0.059$ & $0.013$ & $0.013$& $0.144$  \\   \hline
\end{tabular}}
\end{table}

As shown in Figure~\ref{fig:application}, all four posterior modulations improve  the accuracy of the Gaussian baselines. This finding confirms the practical effectiveness of the approximation framework proposed, while clarifying that the theoretical results derived in Section~\ref{sec_32} find empirical evidence also in practice. As expected, considering more expressive classes increases~the~flexibility of the resulting approximation and hence improves its accuracy~with~respect~to~simpler equivalence relations, such as the central symmetry one underlying the skew-symmetric~correction of \citet{pozza2026skew}. While these flexibility gains often come at the cost of a higher number of target evaluations per sample, Figure~\ref{fig:application} clarifies that carefully-designed modulation schemes, such as the variationally-optimized one derived~in Section~\ref{sec_52}, can achieve with~few target evaluations a remarkable accuracy that aligns with, or even improves, those obtained by substantially more expensive classes. 

Motivated by the above results and by the connection with Markov transition kernels discussed in Section~\ref{sec_42}, we further broaden the scope of our empirical assessment by comparing the approximation quality of the top-performing posterior modulation in Figure~\ref{fig:application} (i.e., the  variationally-optimized solution), with that achieved by MALA \citep[e.g.,][]{roberts1996exponential} and HMC \citep[e.g.,][]{neal2011mcmc}. Specifically, given the Markov transition kernel structure of the proposed modulation framework (see also Algorithm~\ref{alg:adaptive}), it is of interest to investigate in Table~\ref{tab} how the accuracy of the resulting posterior approximation compares with that obtained by state-of-the-art Markov chain Monte Carlo schemes initialized~from~samples~of~the three baseline Gaussians to be improved and run for a number of steps matching the target evaluations required by our variationally-optimized solution. While both MALA~and~HMC are originally designed to provide, at convergence, samples from the target posterior,~such~an early stopping implementation yields realizations from an intermediate approximation of this posterior at a cost comparable to the one of the proposed variationally-optimized solution, thereby motivating a comparison among these different alternatives.

In implementing both MALA and HMC, we precondition the algorithms using the covariance matrix of the baseline Gaussian approximation to be improved and tune  in advance the corresponding step sizes as in \citet[][Algorithm~4]{andrieu2008tutorial}~to~attain~the~asymptotically optimal acceptance rates of $0.57$ \citep{roberts1998optimal} and $0.65$ \citep{beskos2013optimal}, respectively. It is worth noting that, unlike the proposed modulation strategy, both MALA and HMC additionally require at every iteration the evaluation of gradients via reverse-mode automatic differentiation \citep{carpenter2015stan}. Thus, the resulting  computational cost is, in principle,  slightly higher than that of the proposed variationally-optimized modulated approximation. As shown in Table~\ref{tab}, despite this additional access~of~MALA~and HMC  to gradient information, for the same number of target evaluations the proposed posterior modulation outperforms MALA and achieves a performance comparable, or superior, to that of HMC.  This comparison is particularly informative in light of the discussion in Section~\ref{sec_42}. More specifically, the proposed solution relies primarily on global information provided by the baseline Gaussian approximation and by the target distribution informing the modulation factor, whereas MALA and HMC exploit gradient information to adapt the transitions to the local geometry of the target. The fact that these fundamentally different mechanisms attain competitive performance is also an interesting outcome. In terms of future work, it would be worth exploring whether the equivalence-class perspective may also provide a useful avenue for improving Markov chain Monte Carlo samplers.


\vspace{2pt}
\section{\Large 7. Discussion and Future Directions}\label{sec_7}
\vspace{-2pt}

Disintegration over equivalence classes separates the posterior density $\pi$ into a marginal distribution over the classes and a conditional within each class. When the latter is tractable, replacing the within-class conditional of an available approximation with that of the posterior removes one source of error exactly, thereby yielding an improved posterior-modulated approximation that admits direct simulation and is never farther from the posterior under~any $f$-divergence. The interpretation of this correction as a posterior-invariant Markov~transition kernel further allows several equivalence relations to be combined sequentially~for~obtaining flexible approximations at a cost that grows only linearly with the number of modulations. This solution is modular, applies to generic starting approximations $q$ and achieves promising empirical performance in applications (see Section~\ref{sec_6}).

The above benefits motivate future research along several directions. An important~one concerns the choice of the equivalence relations. Those considered in our examples provide~effective and natural extensions of the perturbations employed in targeted skew-symmetric~generalizations of Gaussian approximations \citep{pozza2026skew, kock2026variational,chen2026generalized}. In this respect, the example in Section~\ref{sec_52} takes a step beyond these constructions, but the resulting family can still be generalized, since its classes contain two points and the directions of the reflections are fixed at the principal directions of the covariance matrix of $q$. More flexible parametric families of equivalence relations would therefore broaden the impact of the framework. However, the benefits should be weighed against the additional~training cost, while motivating the design of  methods to automatically select effective~classes. In this respect, it would be also interesting to explore in more detail continuous classes,~such~as~those of Examples~\ref{ex:affine} and \ref{ex:radial}, which are covered by our framework but have not been implemented in this article. For instance, classes along the lines of Example~\ref{ex:radial} change the distance from~a center, and may thus correct tails of $q$ that are lighter or heavier than those of $\pi$. Their use, nonetheless, requires efficient samplers for the posterior conditional within each class, whose construction is an interesting problem in its own right.

Finally, recall that the proposed method is modular and can be applied to any initial~approximation.  Our focus on Gaussian $q$ in the various examples is intended to illustrate~the proposed framework using families of widely adopted approximations.  In this respect, exploring posterior modulation of more general choices of $q$, along with its potential use~as~a building block for more sophisticated approximation schemes, represents~an~interesting~direction for future research.

\vspace{5pt}

{\bf Acknowledgement.}  \smash{F.P. and G.Z. acknowledge support from the European Union~(ERC)}, through the Starting Grant `PrSc-HDBayLe', project number 101076564.

\vspace{8pt}

{\bf Statement on the use of generative AI.} The authors acknowledge the use of Claude Opus 5.5 (Anthropic) in proofreading and code implementation. All outputs were reviewed and validated by the authors, who take full responsibility for the content of the article.

\vspace{8pt}

\vspace{80pt}

\setcounter{section}{0}
\renewcommand{\thesection}{\Alph{section}}
\numberwithin{table}{section}
\numberwithin{figure}{section}
\numberwithin{equation}{section}
\numberwithin{theorem}{section}

\fontsize{12}{20.6}\selectfont

\section{\Large A. Supplementary Material}\label{sec_app}
\vspace{20pt}

\subsection{\Large A.1 Proofs for Section 3.1}\label{sec_app1}

The following lemma recalls basic background facts about the posterior decomposition that are useful for our purposes. We collect them here and  provide a proof for self-containedness. Throughout, we adopt the notation and conventions in Sections~\ref{sec_2}--\ref{sec_3} of the main article. 

\begin{lemma}\label{lem:modulated}
\em Let $\pi$ and $q$ be mutually absolutely continuous. Then
\begin{enumerate}
\item[(i)] $\bar q$ is absolutely continuous with respect to $\bar\pi$, and \eqref{eq:modulated} does not depend on the version~of~$w_\pi$.
\item[(ii)] $q_{\equiv}$ is a probability measure on $\R^d$.
\item[(iii)] the marginal of $q_{\equiv}$ over the equivalence classes is $\bar q$ and its modulation factor is $w_\pi$, that is, $q_{\equiv}=\bar q w_\pi$.
\item[(iv)] if $\theta\sim q_{\equiv}$, $\theta'\sim q$ and $h$ is a measurable function that is constant on each class, then $h(\theta)$ and $h(\theta')$ have the same distribution.
\end{enumerate}
\end{lemma}

\begin{proof}
(i) If $B\in\mathcal B(\overline{\Theta})$ satisfies $\bar\pi(B)=0$, then $\pi\big(r_{\equiv}^{-1}(B)\big)=0$. Since $q$ is absolutely continuous with respect to $\pi$ this implies $\bar q(B)=q\big(r_{\equiv}^{-1}(B)\big)=0$. Two versions of $w_\pi$ coincide~outside a $\bar\pi$-null set, which is therefore also $\bar q$-null, so that they give the same right-hand side in \eqref{eq:modulated}.

(ii) Since $w_\pi$ is a probability kernel, $\bar\theta\mapsto w_\pi(\bar\theta,A)$ is measurable for every $A\in\mathcal B(\R^d)$, so that $q_{\equiv}(A)$ is well defined, and $q_{\equiv}$ is the mixture of the probability measures $w_\pi(\bar\theta,\cdot)$ with mixing distribution $\bar q$. Indeed, $q_{\equiv}(\R^d)= 1$, $q_{\equiv}(\emptyset)= 0$ and, for every sequence $A_1,A_2,\dots$ of mutually disjoint sets $A_k \in \mathcal{B}(\R^d)$, $k \in \N$,
$$
q_{\equiv}( \cup_{k}A_k) 
=
\int \bar{q}(\D \bar \theta) w_\pi(\bar\theta, \cup_{k}A_k) 
=
\sum\nolimits_k \int \bar{q}(\D \bar \theta) w_\pi(\bar\theta, A_k)
=
\sum\nolimits_k q_{\equiv}(A_k),
$$
where the second equality follows from the countable additivity of each $w_\pi(\bar\theta,\cdot)$ and from the monotone convergence theorem, which allows the sum and the integral to be interchanged.
\vspace{8pt}

(iii) By Definition~\ref{def:posterior-disintegration} and (i), $w_\pi\big(\bar\theta,r_{\equiv}^{-1}(\bar\theta)\big)=1$, that is, $w_\pi(\bar\theta,\cdot)$ is concentrated~on~the~class $\bar\theta$, for $\bar q$-almost every $\bar\theta$. Let $B\in\mathcal B(\overline{\Theta})$. Since $r_{\equiv}^{-1}(B)$ is the union of the classes in $B$,~for~such $\bar\theta$ the measure $w_\pi(\bar\theta,\cdot)$ assigns probability one to $r_{\equiv}^{-1}(B)$ if $\bar\theta\in B$,~and~probability~zero~otherwise. Hence
$$
q_{\equiv}\big(r_{\equiv}^{-1}(B)\big)
=\int_{\overline{\Theta}} w_\pi\big(\bar\theta,r_{\equiv}^{-1}(B)\big)\,\bar q(\D\bar\theta)
=\int_{B}\bar q(\D\bar\theta)
=\bar q(B),
$$
that is, the marginal of $q_{\equiv}$ over the equivalence classes is $\bar q$. Since $w_\pi(\bar\theta,\cdot)$ is supported~on~the class $\bar\theta$ for $\bar q$-almost every $\bar\theta$, \eqref{eq:modulated} is then a disintegration of $q_{\equiv}$ in the sense of Definition~\ref{def:posterior-disintegration},~with modulation factor $w_\pi$.

\vspace{8pt}

(iv) Let $\theta'\sim q$ and $(\theta\mid\theta')\sim w_\pi([\theta']_{\equiv},\cdot)$, so that $\theta\sim q_{\equiv}$ by Section~\ref{sec_33}. By (iii), $\theta\in[\theta']_{\equiv}$ almost surely, and hence $h(\theta)=h(\theta')$ almost surely.
\end{proof}

The following lemma provides a self-contained proof of \eqref{eq:finite-density}.
\begin{lemma}\label{lem:finite}
\em In the setting of Example~\ref{ex:finite}, let $\mathcal G=\{T_1,\ldots,T_K\}$ and assume that the class~of almost every $\theta\in\R^d$ contains $K$ distinct points. Then $q_{\equiv}$ has Lebesgue density \begin{equation}\label{eq:finite-density:appendix}
 q_{\equiv}(\theta)=
\left[\sum\nolimits_{\theta'\in[\theta]_{\equiv}}q(\theta')\right]
 \frac{\widetilde\pi(\theta)}{\sum_{\theta'\in[\theta]_{\equiv}}\widetilde\pi(\theta')}.
\end{equation}
\end{lemma}

\begin{proof}
Let $A\in\mathcal B(\R^d)$. Since $\bar q$ is the pushforward of $q$ under $r_{\equiv}$, \eqref{eq:modulated} can be rewritten as
$$
 q_{\equiv}(A)=\int_{\overline{\Theta}}w_\pi(\bar\theta,A)\,\bar q(\D\bar\theta)
 =\int_{\R^d}w_\pi([\theta']_{\equiv},A)\,q(\theta')\,\D\theta'.
$$
For almost every $\theta'$, the class $[\theta']_{\equiv}$ consists of the $K$ distinct points $T_1(\theta'),\ldots,T_K(\theta')$. Hence, using the fact that $w_\pi(\bar\theta,\cdot)$ is defined on $K$ different points, we can write 
$$
 q_{\equiv}(A)
 =
 \sum\nolimits_{k=1}^K
 \int_{\R^d} \mathbf{1}_{\{ T_k(\theta') \in A \}}
 w_\pi([\theta']_{\equiv},T_k(\theta'))
 \,q(\theta')\,\D\theta'.
$$
In the $k$th integral, reparametrize the integrand as $\theta=T_k(\theta')$. This preserves Lebesgue~measure, satisfies $[\theta]_{\equiv}=[\theta']_{\equiv}$, and it gives
\begin{equation}
\label{eq:finite-density:appendix:help1}
  q_{\equiv}(A)=\int_A w_\pi([\theta]_{\equiv},\theta)\sum\nolimits_{k=1}^K q\big(T_k^{-1}(\theta)\big)\,\D\theta.   
\end{equation}
Since $T_1^{-1},\ldots,T_K^{-1}$ are again the elements of $\mathcal G$, the points $T_1^{-1}(\theta),\ldots,T_K^{-1}(\theta)$ are those of $[\theta]_{\equiv}$, so that $\sum_{k=1}^K q(T_k^{-1}(\theta))=\sum_{\theta'\in[\theta]_{\equiv}}q(\theta')$. By \eqref{eq:finite-conditional}, the integrand of \eqref{eq:finite-density:appendix:help1} is \eqref{eq:finite-density:appendix}.
\end{proof}

\vspace{15pt}
\subsection{\Large A.2 Proofs for Section 3.2}\label{sec_app2}
The following lemma provides basic results that are useful to prove the theory in Section~\ref{sec_32}
\vspace{-25pt}
\begin{lemma}\label{lem:f-chain} \em
Let $\pi$ and $q$ be mutually absolutely continuous, and $f$ be as in Section~\ref{sec_321}.~In addition, let $\rho(\theta)=(\D\pi/\D q)(\theta)$ and, for $\bar\theta\in\overline{\Theta}$, let $a(\bar\theta)=\int_{\R^d}\rho(\theta)\,w_q(\bar\theta,\D\theta)$. Then
\begin{enumerate}
\item[(i)] $a(\bar\theta)
=
(\D\bar\pi/\D\bar q)(\bar\theta)
$ for $\bar q$-almost every $\bar\theta$.
\item[(ii)] For $\bar\pi$-almost every $\bar\theta$ and $w_q(\bar\theta,\cdot)$-almost every $\theta$,
$$\big(\D w_\pi(\bar\theta,\cdot)/\D w_q(\bar\theta,\cdot)\big)(\theta)
=
\rho(\theta)/a(\bar\theta).
$$
\item[(iii)] for $\bar q$-almost every $\bar\theta$, the quantity
$$
J_f(\bar\theta)=\int_{\R^d}f\big(\rho(\theta)\big)\,w_q(\bar\theta,\D\theta)-f\big(a(\bar\theta)\big)
$$
is well defined, belongs to $[0,\infty]$, equals zero whenever $w_q(\bar\theta,\cdot)=w_\pi(\bar\theta,\cdot)$, and
\begin{equation}\label{eq:f-chain:app}
 D_f(\pi\Vert q)=
 D_f(\bar\pi\Vert\bar q)
 +
 \int_{\overline{\Theta}}J_f(\bar\theta)\,\bar q(\D\bar\theta).
\end{equation}
\end{enumerate}
\end{lemma}

\begin{proof}
By \eqref{eq:q-disintegration}, every measurable function $h \, : \, \R^d \to [0, \infty)$ satisfies
\begin{equation} \label{lem:f-chain:help:0}
\int_{\R^d} h(\theta)\,q(\D \theta)
=
\int_{\overline{\Theta}}
\left[
\int_{\R^d} h(\theta)\, w_q(\bar{\theta},\D\theta)
\right]
\bar q(\D\bar\theta).
\end{equation}
Moreover, for $\bar q$-almost every $\bar\theta$, $w_q(\bar\theta,\cdot)$ is concentrated on the class $\bar\theta$, so that,~for~every~function $g \, : \, \overline{\Theta} \to \R$, $g(r_{\equiv}(\theta))=g(\bar\theta)$ for $w_q(\bar\theta,\cdot)$-almost every $\theta$. Recalling these facts, we now prove (i)-(ii) and (iii).

\vspace{8pt}
\noindent (i) It is sufficient to note that, for every  $B\in\mathcal B(\overline{\Theta})$, it holds that
\begin{align*}
 \bar\pi(B)
 = 
 \int_{\R^d}
 \mathbbm{1}_{ \{ r_{\equiv}(\theta) \in B \} }
 \rho(\theta) q(\D\theta) 
 = 
\int_{\overline{\Theta}}
 \mathbbm{1}_{ \{ r_{\equiv}(\theta) \in B \} }
 \int_{\R^d}\rho(\theta)
 w_q(\bar\theta,\D\theta) \bar q(\D\bar\theta)
 =\int_B a(\bar\theta)\,\bar q(\D\bar\theta).  
\end{align*}

\vspace{15pt}
\noindent (ii) Since $\pi$ and $q$ are mutually absolutely continuous by assumption, so are $\bar{\pi}$ and $\bar{q}$. Hence, by (i), $0<a(\bar\theta)<\infty$ for $\bar{\pi}$-almost every $\bar\theta$. For such $\bar{\theta}$ and $A \in \mathcal{B}(\R^d)$, define
\begin{equation} \label{lem:f-chain:help:1}
\nu(\bar{\theta},A) = \frac{\int_{A} \rho(\theta)\, w_q(\bar{\theta}, \D \theta) }{a(\bar{\theta})},
\end{equation}
and let $\nu(\bar{\theta},A) = w_{\pi}(\bar{\theta}, A)$ otherwise. Then $\nu$ is a probability kernel and, for $\bar\pi$-almost every $\bar\theta$, $\nu(\bar\theta,\cdot)$ is concentrated on $\bar\theta$. To prove (ii), it is sufficient to show that $\nu(\bar{\theta},\cdot)=w_{\pi}(\bar{\theta}, \cdot)$ for $\bar\pi$-almost every $\bar\theta$. To this end, by (i), \eqref{lem:f-chain:help:0} and \eqref{lem:f-chain:help:1}
\begin{align*}
\int_{\overline{\Theta}}\nu(\bar\theta,A)\,\bar\pi(\D\bar\theta)
&=\int_{\overline{\Theta}}\nu(\bar\theta,A)\,a(\bar\theta)\,\bar q(\D\bar\theta)\\
&=\int_{\overline{\Theta}}\int_{A}\rho(\theta)\,w_q(\bar{\theta}, \D \theta)\,\bar q(\D\bar\theta)
=\int_A \rho(\theta)\, q( \D \theta) = \pi(A).
\end{align*}
Therefore $\nu$ defines a disintegration of $\pi$, and, since $w_\pi$ is determined only $\bar\pi$-almost surely, $\nu(\bar\theta,\cdot)=w_\pi(\bar\theta,\cdot)$ for $\bar\pi$-almost every $\bar\theta$.

\vspace{15pt}
\noindent (iii) First notice that, since $a(\bar{\theta}) = \int_{\R^d} \rho(\theta)\, w_q(\bar\theta,\D\theta)$ and $f$ is convex, a direct application of Jensen's inequality gives
\begin{equation} \label{lem:f-chain:help:2}
J_f(\bar\theta)=\int_{\R^d}f\big(\rho(\theta)\big)\,w_q(\bar\theta,\D\theta)-f\big(a(\bar\theta)\big) \geq 0
\end{equation}
for $\bar q$-almost every $\bar\theta$. Moreover, $J_f(\bar\theta)=0$ whenever $w_q(\bar\theta,\cdot)=w_\pi(\bar\theta,\cdot)$, since  by (ii), $\rho(\theta)=a\big(r_{\equiv}(\theta)\big)$ for $w_q(\bar\theta,\cdot)$-almost every $\theta$. To conclude the proof, it is enough to add and subtract $f\big(a(\bar\theta)\big)$ inside the integral over $\overline{\Theta}$ in $D_f(\pi\Vert q)$, which, using \eqref{lem:f-chain:help:0}, gives
\begin{align*}
    D_f(\pi\Vert q)
    & =
    \int_{\overline{\Theta}} f\big(a(\bar\theta)\big)\, \bar{q}(\D\bar{\theta})
    +
    \int_{\overline{\Theta}}
    \left \lbrace
    \left[
    \int_{\R^d} f\big(\rho(\theta)\big)\, w_q(\bar{\theta},\D\theta)
    \right]
    -
    f\big(a(\bar\theta)\big)
    \right \rbrace
    \bar q(\D\bar\theta) \\
    & =
    D_f(\bar{\pi} \Vert \bar{q})
    +
    \int_{\overline{\Theta}}
    J_f(\bar\theta)\, \bar q(\D\bar\theta),
\end{align*}
where the last equality follows from (i) and \eqref{lem:f-chain:help:2}. Here \eqref{lem:f-chain:help:0} applies to $h=f\circ\rho$,~and~the~integrals can be split, because, by convexity, we have that  $f(t)\geq\alpha+\beta t$ for some $\alpha,\beta\in\R$,~and hence the negative parts of $f(\rho(\theta))$ and $f(a(\bar\theta))$ are integrable. 
\end{proof}

\vspace{10pt}
\subsubsection{\large Proof of Theorem~\ref{thm:improvement}}
\begin{proof}[]
The measures $q_{\equiv}$ and $\pi$ have the same posterior modulation factor $w_\pi$. Thus, by part (ii) of Lemma~\ref{lem:f-chain}, $(\D\pi/\D q_{\equiv})(\theta)=a([\theta]_{\equiv})$ for $q_{\equiv}$-almost every $\theta$. Substituting this into \eqref{eq:f-chain} gives
$$
 D_f(\pi\Vert q_{\equiv})
 =
 D_f(\bar\pi\Vert\bar q)
 \leq
 D_f(\pi\Vert q),
$$
which proves \eqref{eq:f-forward}. Equation~\eqref{eq:f-reverse} follows from the same argument with $\pi$ and $q$ reversed.~Finally, to prove \eqref{eq:optimality}, note that the marginal of $q_*$ over the equivalence classes is $\bar q$, so that,~by \eqref{eq:f-chain}, $D_f(\pi\Vert q_*)\geq D_f(\bar\pi\Vert\bar q)=D_f(\pi\Vert q_{\equiv})$, and similarly for the reverse divergence.
\end{proof}
\vspace{10pt}

\subsubsection{\large Proof of Theorem~\ref{thm:nesting}}
\begin{proof}[]
Let $\bar{q}_A$ and $\bar{q}_B$ denote the pushforwards of $q$ onto $\overline{\Theta}_A$ and $\overline{\Theta}_B$, and $\bar\pi_B$ that of $\pi$ onto~$\overline{\Theta}_B$. Since $r_{\equiv_B}=s\circ r_{\equiv_A}$, for every $B\in\mathcal B(\overline{\Theta}_B)$ it holds that $r_{\equiv_B}^{-1}(B) = r_{\equiv_A}^{-1}(s^{-1}(B))$. Moreover, by Lemma~\ref{lem:modulated}, the marginal of $q_{\equiv_A}$ over the classes of $\equiv_A$ is $\bar q_A$. This implies that
$$
 q_{\equiv_A}(r_{\equiv_B}^{-1}(B))
 =\bar{q}_A(s^{-1}(B))
 =q(r_{\equiv_B}^{-1}(B)).
$$
Hence $q$ and $q_{\equiv_A}$ share the same marginal $\bar q_B$ over the classes of $\equiv_B$. Moreover, $\pi$ and $q_{\equiv_A}$ are mutually absolutely continuous, since both are obtained by mixing the same modulation factor with the mutually absolutely continuous measures $\bar\pi_A$ and $\bar q_A$. This fact, combined~with \eqref{eq:f-chain:app} applied under $\equiv_B$, gives, for every $f$,
$$
 D_f(\pi\Vert q_{\equiv_A})
 =D_f(\bar\pi_B \Vert \bar{q}_B)+\int_{\overline{\Theta}_B}J_f(\bar\theta)\,\bar{q}_B(\D\bar\theta)
 \geq D_f(\bar\pi_B \Vert \bar{q}_B)
 =D_f(\pi \Vert q_{\equiv_B}),
$$
where the last equality follows from \eqref{eq:f-forward}. The second inequality in \eqref{eq:nesting} can be proved in the same way, exchanging the roles of the two arguments in the $f$-divergence, which is possible since Lemma~\ref{lem:f-chain} holds for any pair of mutually absolutely continuous probability measures, and using \eqref{eq:f-reverse}.
\end{proof}

\vspace{15pt}

\subsubsection{\large Assumptions and proof of Proposition~\ref{prop:rates}}
The following conditions are required for Proposition~\ref{prop:rates}. These conditions coincide with those of \citet[][Theorem~3]{pozza2026skew} and are similar to the assumptions used by \citet{durante2023skewed} in order to establish a skewed extension of the Bernstein--von Mises theorem \citep[see, e.g.,][]{van2000asymptotic}. As discussed in these works, such assumptions are natural extensions of the conditions commonly adopted to establish the asymptotic Gaussianity of the posterior, and are needed to control more accurately the remainder terms in the Taylor expansion of the posterior about its mode. They are satisfied by several commonly used statistical models, including regular exponential families and generalized linear models. Below, $\Vert\cdot\Vert$ denotes the Euclidean norm of a vector and the spectral norm of a matrix or array.

\begin{assumption}\label{ass:1}
\em For every $n\in\N$, the observed data $y_1,\ldots,y_n$ are realizations of the random variables $Y_1,\ldots,Y_n$ with joint law $P_0^n$, which need not belong to the parametric family $\{P_\theta^n:\theta\in\R^d\}$. Moreover, the Kullback--Leibler projection $P^n_{\theta_*}$ of $P_0^n$ onto $\{P_\theta^n:\theta\in\R^d\}$ is unique.
\end{assumption}

\begin{assumption}\label{ass:2}
\em The log-prior density $\log p(\theta)$ is four times continuously differentiable in a neighbourhood of $\theta_*$, and $0<p(\theta_*)<\infty$.
\end{assumption}

\begin{assumption}\label{ass:3}
\em For every sequence $M_n\to\infty$, there exists a positive constant $c_1$ such that
$$
 \lim_{n\to\infty}P_0^n\bigg[\sup\nolimits_{\Vert\theta-\theta_*\Vert>M_n d^{1/2}/n^{1/2}}
 \frac{\log L_n(\theta)-\log L_n(\theta_*)}{n}<-\frac{c_1M_n^2d}{n}\bigg]=1.
$$
\end{assumption}

\begin{assumption}\label{ass:4}
\em The posterior mode, defined as $\hat\theta_n=\arg\max_{\theta\in\R^d}\{\log L_n(\theta)+\log p(\theta)\}$,~satisfies $\E_{P_0^n}(\Vert\hat\theta_n-\theta_*\Vert^2)=O(d/n)$.
\end{assumption}

\begin{assumption}\label{ass:5}
\em There exist positive constants $\bar\eta_1$ and $\bar\eta_2$ such that the event
$$
 \hat A_{n,0}=\{\lambda_{\min}(n\Sigma_n)>\bar\eta_1\}\cap\{\lambda_{\max}(n\Sigma_n)<\bar\eta_2\},
$$
satisfies $P_0^n(\hat A_{n,0})=1-o(1)$. Moreover, there exist positive constants $\delta$ and $C$ such that
\begin{align*}
 &\Vert(\partial^{\otimes 3}/\partial^{\otimes 3}\theta)\log\pi_n(\theta)/n\Vert<C,
 \qquad
 \Vert(\partial^{\otimes 4}/\partial^{\otimes 4}\theta)\log\pi_n(\theta)/n\Vert<C,\\
 &\Vert(\partial^{\otimes 2}/\partial^{\otimes 2}\theta)\log p(\theta)\Vert<C,
\end{align*}
hold uniformly over $B_\delta(\hat\theta_n)=\{\theta\in\R^d:\Vert\hat\theta_n-\theta\Vert<\delta\}$, with $P_0^n$-probability tending~to~one. Here, for a generic function $g$, $(\partial^{\otimes u}/\partial^{\otimes u}\theta)\,g(\theta)$ denotes the $d^u$-dimensional array~of~the~$u$th-order derivatives of $g$ at $\theta$.
\end{assumption}

\begin{proof}[Proof of Proposition~\ref{prop:rates}]
The total variation distance is the $f$-divergence with $f(t)=|t-1|/2$. For each $n$ and each dataset, Theorem~\ref{thm:nesting}, applied to $\equiv_S$ and $\equiv$, gives 
\begin{equation} \label{eq:help:prop:asymp:0}
 D_{\mathrm{TV}}(\pi_n,q_{\equiv}^{\mathrm{lap,n}})
\leq
D_{\mathrm{TV}}(\pi_n,q_{\equiv_S}^{\mathrm{lap,n}}).   
\end{equation}
Since $q^{\mathrm{lap,n}}$ is centrally symmetric about $\hat\theta_n$, $q_{\equiv_S}^{\mathrm{lap,n}}$ is the skew-symmetric approximation of \citet{pozza2026skew}. Under the Assumptions~\ref{ass:1}--\ref{ass:5}, \citet[][Theorem~3]{pozza2026skew} shows that $D_{\mathrm{TV}}(\pi_n,q^{\mathrm{lap,n}})=\mathcal{\widetilde O}_{P_0^n}(d^{3/2}/n^{1/2})$ and $D_{\mathrm{TV}}(\pi_n,q_{\equiv_S}^{\mathrm{lap,n}})=\mathcal{\widetilde O}_{P_0^n}(d^3/n)$.~This~result,~combined with \eqref{eq:help:prop:asymp:0}, proves Proposition~\ref{prop:rates}.
\end{proof}

\vspace{20pt}
\subsection{\Large A.3 Proofs for Section 4}\label{sec_app3}
\begin{proof}[Proof of Theorem~\ref{thm:variance}]
By Section~\ref{sec_33},
$$
\operatorname{Var}(\widehat g_M^{\mathrm{RB}})
\leq
\operatorname{Var}(\widehat g_M^{\mathrm{MC}})
=
\frac{\operatorname{Var}_{q_{\equiv}}(g)}{M}
\leq
\frac{\E_{q_{\equiv}}(g^2)}{M}.
$$
Furthermore, by Lemma~\ref{lem:f-chain}~(ii), for $\bar q$-almost every $\bar\theta$ the density of $w_\pi(\bar\theta,\cdot)$ with respect to $w_q(\bar\theta,\cdot)$ is $\rho(\theta)/a(\bar\theta)$. 

Hence, for any $A\in\mathcal B(\R^d)$, \eqref{eq:modulated} and \eqref{eq:q-disintegration} give
$$
 q_{\equiv}(A)
 =
 \int_{\overline{\Theta}}w_\pi(\bar\theta,A)\,\bar q(\D\bar\theta)
 =
 \int_{\overline{\Theta}}\int_A\frac{\rho(\theta)}{a(\bar\theta)}\,w_q(\bar\theta,\D\theta)\,\bar q(\D\bar\theta)
 =
 \int_A\frac{\rho(\theta)}{a([\theta]_{\equiv})}\,q(\D\theta),
$$
where the last equality uses the fact that, for $\bar q$-almost every $\bar\theta$, $w_q(\bar\theta,\cdot)$ is concentrated~on~$\bar\theta$. Therefore, for $q$-almost every $\theta$,
\begin{equation} \label{help:thm:variance:0}
\frac{\D q_{\equiv}}{\D q}(\theta)
=
\frac{\rho(\theta)}{a([\theta]_{\equiv})}
=
\frac{\D w_\pi([\theta]_{\equiv},\cdot)}{\D w_q([\theta]_{\equiv},\cdot)}(\theta).
\end{equation}
Hence, by H\"older's inequality,
$$
 \E_{q_{\equiv}}(g^2)
 =
 \int_{\R^d} g(\theta)^2\, \frac{\rho(\theta)}{a([\theta]_{\equiv})}\,q(\D\theta)
 \leq
 \E_q\big(|g|^{2p}\big)^{1/p}
 \,
 \E_q\left([{\D q_{\equiv}}/{\D q}]^r\right)^{1/r},
$$
which proves \eqref{eq:variance-general}.

For \eqref{eq:variance-finite}, let $\bar\theta=\{\theta^{(1)},\ldots,\theta^{(K)}\}$ be a class with $K$ distinct points. Since $w_q(\bar\theta,\theta^{(k)})=1/K$, \eqref{help:thm:variance:0} gives $(\D q_{\equiv}/\D q)(\theta^{(k)})=K\,w_\pi(\bar\theta,\theta^{(k)})$, which, in turn, implies
$$
 \int_{\R^d}
 \left[
 \frac{\D q_{\equiv}}{\D q}(\theta)
 \right]^r
 \,w_q(\bar\theta,\D\theta)
 =
 \frac{1}{K}
 \sum_{k=1}^K [K\, w_\pi(\bar\theta,\theta^{(k)} ]^r
 =K^{r-1}\sum_{k=1}^K w_\pi(\bar\theta,\theta^{(k)})^r
 \leq K^{r-1},
$$
because $w_\pi(\bar\theta,\theta^{(k)}) \in[0,1]$ and $\sum_{k=1}^K w_\pi(\bar\theta,\theta^{(k)})=1$. By \eqref{eq:q-disintegration}, $\E_q\big([\D q_{\equiv}/\D q]^r\big)$ is the integral with respect to $\bar q$ of the left-hand side of the previous display. Since this is at most $K^{r-1}$~for $\bar q$-almost every $\bar\theta$, it follows that $\E_q([\D q_{\equiv}/\D q]^r)\leq K^{r-1}$, and \eqref{eq:variance-finite} follows from \eqref{eq:variance-general}.
\end{proof}

\makeatletter
\renewcommand{\bibfont}{\fontsize{10}{13.3}\selectfont}
\makeatother
\bibliographystyle{abbrvnat}
\bibliography{references.bib}

\begin{thebibliography}{55}
\providecommand{\natexlab}[1]{#1}
\providecommand{\url}[1]{\texttt{#1}}
\expandafter\ifx\csname urlstyle\endcsname\relax
  \providecommand{\doi}[1]{doi: #1}\else
  \providecommand{\doi}{doi: \begingroup \urlstyle{rm}\Url}\fi

\bibitem[Adrian et~al.(2026)Adrian, Giannone, Luciani, and
  West]{adrian2026predictive}
T.~Adrian, D.~Giannone, M.~Luciani, and M.~West.
\newblock Predictive concordance for parameter optimisation and mixture
  synthesis.
\newblock \emph{arXiv preprint arXiv:2606.14382}, 2026.

\bibitem[Ali and Silvey(1966)]{ali1966general}
S.~M. Ali and S.~D. Silvey.
\newblock A general class of coefficients of divergence of one distribution
  from another.
\newblock \emph{Journal of the Royal Statistical Society: Series B},
  28\penalty0 (1):\penalty0 131--142, 1966.

\bibitem[Andrieu and Thoms(2008)]{andrieu2008tutorial}
C.~Andrieu and J.~Thoms.
\newblock A tutorial on adaptive {MCMC}.
\newblock \emph{Statistics and Computing}, 18\penalty0 (4):\penalty0 343--373,
  2008.

\bibitem[Azzalini and Capitanio(2003)]{azzalini2003distributions}
A.~Azzalini and A.~Capitanio.
\newblock Distributions generated by perturbation of symmetry with emphasis on
  a multivariate skew t-distribution.
\newblock \emph{Journal of the Royal Statistical Society: Series B},
  65\penalty0 (2):\penalty0 367--389, 2003.

\bibitem[Baydin et~al.(2018)Baydin, Pearlmutter, Radul, and
  Siskind]{baydin2018automatic}
A.~G. Baydin, B.~A. Pearlmutter, A.~A. Radul, and J.~M. Siskind.
\newblock Automatic differentiation in machine learning: a survey.
\newblock \emph{Journal of Machine Learning Research}, 18\penalty0
  (153):\penalty0 1--43, 2018.

\bibitem[Beskos et~al.(2013)Beskos, Pillai, Roberts, Sanz-Serna, and
  Stuart]{beskos2013optimal}
A.~Beskos, N.~Pillai, G.~O. Roberts, J.-M. Sanz-Serna, and A.~M. Stuart.
\newblock Optimal tuning of the hybrid {Monte Carlo} algorithm.
\newblock \emph{Bernoulli}, 19\penalty0 (5A):\penalty0 1501--1534, 2013.

\bibitem[Bishop(2006)]{intro_bishop2006}
C.~M. Bishop.
\newblock \emph{Pattern Recognition and Machine Learning}.
\newblock Springer, 2006.

\bibitem[Blei et~al.(2017)Blei, Kucukelbir, and McAuliffe]{blei2017variational}
D.~M. Blei, A.~Kucukelbir, and J.~D. McAuliffe.
\newblock Variational inference: A review for statisticians.
\newblock \emph{Journal of the American Statistical Association}, 112\penalty0
  (518):\penalty0 859--877, 2017.

\bibitem[Carpenter et~al.(2017)Carpenter, Gelman, Hoffman, Lee, Goodrich,
  Betancourt, Brubaker, Guo, Li, and Riddell]{carpenter2015stan}
B.~Carpenter, A.~Gelman, M.~D. Hoffman, D.~Lee, B.~Goodrich, M.~Betancourt,
  M.~A. Brubaker, J.~Guo, P.~Li, and A.~Riddell.
\newblock Stan: A probabilistic programming language.
\newblock \emph{Journal of Statistical Software}, 76\penalty0 (1):\penalty0
  1--32, 2017.

\bibitem[Challis and Barber(2013)]{intro_challis2013}
E.~Challis and D.~Barber.
\newblock Gaussian {Kullback--Leibler} approximate inference.
\newblock \emph{Journal of Machine Learning Research}, 14:\penalty0 2239--2286,
  2013.

\bibitem[Chatterjee and Diaconis(2018)]{chatterjee2018sample}
S.~Chatterjee and P.~Diaconis.
\newblock The sample size required in importance sampling.
\newblock \emph{The Annals of Applied Probability}, 28\penalty0 (2):\penalty0
  1099--1135, 2018.

\bibitem[Chen and Tan(2026)]{chen2026generalized}
A.~Chen and L.~Tan.
\newblock Generalized reparametrized variational {Bayes} with skew-symmetric
  normalization.
\newblock \emph{arXiv preprint arXiv:2607.16698}, 2026.

\bibitem[Chopin and Ridgway(2017)]{chopin2017leave}
N.~Chopin and J.~Ridgway.
\newblock Leave {Pima Indians} alone: Binary regression as a benchmark for
  {Bayesian} computation.
\newblock \emph{Statistical Science}, 32\penalty0 (1):\penalty0 64--87, 2017.

\bibitem[Cichocki and Amari(2010)]{cichocki2010families}
A.~Cichocki and S.-I. Amari.
\newblock Families of alpha-beta-and gamma-divergences: Flexible and robust
  measures of similarities.
\newblock \emph{Entropy}, 12\penalty0 (6):\penalty0 1532--1568, 2010.

\bibitem[Csisz{\'a}r(1963)]{csiszar1963informationstheoretische}
I.~Csisz{\'a}r.
\newblock Eine informationstheoretische ungleichung und ihre anwendung auf den
  beweis der ergodizit{\"a}t von markoffschen ketten.
\newblock \emph{A Magyar Tudom{\'a}nyos Akad{\'e}mia Matematikai Kutat{\'o}
  Int{\'e}zet{\'e}nek K{\"o}zlem{\'e}nyei}, 8\penalty0 (1-2):\penalty0 85--108,
  1963.

\bibitem[Dehaene and Barthelm{\'e}(2018)]{intro_dehaene2018}
G.~Dehaene and S.~Barthelm{\'e}.
\newblock Expectation propagation in the large data limit.
\newblock \emph{Journal of the Royal Statistical Society: Series B},
  80\penalty0 (1):\penalty0 199--217, 2018.

\bibitem[Durante et~al.(2024)Durante, Pozza, and Szab{\'o}]{durante2023skewed}
D.~Durante, F.~Pozza, and B.~Szab{\'o}.
\newblock Skewed {Bernstein--von Mises} theorem and skew-modal approximations.
\newblock \emph{The Annals of Statistics}, 52\penalty0 (6):\penalty0
  2714--2737, 2024.

\bibitem[Fasano et~al.(2022)Fasano, Durante, and Zanella]{fasanoscalable}
A.~Fasano, D.~Durante, and G.~Zanella.
\newblock Scalable and accurate variational {Bayes} for high-dimensional binary
  regression models.
\newblock \emph{Biometrika}, 109\penalty0 (4):\penalty0 901--919, 2022.

\bibitem[Gelman et~al.(2013)Gelman, Carlin, Stern, and
  Rubin]{gelman1995bayesian}
A.~Gelman, J.~B. Carlin, H.~S. Stern, and D.~B. Rubin.
\newblock \emph{Bayesian Data Analysis (Third Edition)}.
\newblock Chapman and Hall/CRC, 2013.

\bibitem[Goplerud et~al.(2025)Goplerud, Papaspiliopoulos, and
  Zanella]{intro_goplerud2025}
M.~Goplerud, O.~Papaspiliopoulos, and G.~Zanella.
\newblock Partially factorized variational inference for high-dimensional mixed
  models.
\newblock \emph{Biometrika}, 112\penalty0 (2):\penalty0 asae067, 2025.

\bibitem[Hastings(1970)]{hastings1970monte}
W.~Hastings.
\newblock Monte {C}arlo sampling methods using {M}arkov chains and their
  applications.
\newblock \emph{Biometrika}, 57\penalty0 (1):\penalty0 97--109, 04 1970.

\bibitem[Hoffman and Blei(2015)]{intro_hoffman2015}
M.~Hoffman and D.~Blei.
\newblock Stochastic structured variational inference.
\newblock In \emph{Proceedings of the Eighteenth International Conference on
  Artificial Intelligence and Statistics}, volume~38 of \emph{Proceedings of
  Machine Learning Research}, pages 361--369. PMLR, 2015.

\bibitem[Jupp et~al.(2016)Jupp, Regoli, and Azzalini]{jupp2016general}
P.~Jupp, G.~Regoli, and A.~Azzalini.
\newblock A general setting for symmetric distributions and their relationship
  to general distributions.
\newblock \emph{Journal of Multivariate Analysis}, 148:\penalty0 107--119,
  2016.

\bibitem[Kasprzak et~al.(2025)Kasprzak, Giordano, and
  Broderick]{kasprzak2022good}
M.~J. Kasprzak, R.~Giordano, and T.~Broderick.
\newblock How good is your {Laplace} approximation of the {Bayesian} posterior?
  finite-sample computable error bounds for a variety of useful divergences.
\newblock \emph{Journal of Machine Learning Research}, 26\penalty0
  (87):\penalty0 1--81, 2025.

\bibitem[Katsevich(2025)]{katsevich2023improved}
A.~Katsevich.
\newblock Improved dimension dependence in the {B}ernstein von {M}ises theorem
  via a new {L}aplace approximation bound.
\newblock \emph{Information and Inference: A Journal of the IMA}, 14:\penalty0
  1--45, 2025.

\bibitem[Katsevich and Rigollet(2024)]{intro_katsevichrigollet2024}
A.~Katsevich and P.~Rigollet.
\newblock On the approximation accuracy of {Gaussian} variational inference.
\newblock \emph{The Annals of Statistics}, 52\penalty0 (4):\penalty0
  1384--1409, 2024.
\newblock \doi{10.1214/24-AOS2393}.

\bibitem[Kingma et~al.(2016)Kingma, Salimans, Jozefowicz, Chen, Sutskever, and
  Welling]{intro_kingma2016}
D.~P. Kingma, T.~Salimans, R.~Jozefowicz, X.~Chen, I.~Sutskever, and
  M.~Welling.
\newblock Improved variational inference with inverse autoregressive flow.
\newblock In \emph{Advances in Neural Information Processing Systems},
  volume~29, pages 1--9, 2016.

\bibitem[Kock et~al.(2026)Kock, Tan, Bansal, and Nott]{kock2026variational}
L.~Kock, L.~S.~L. Tan, P.~Bansal, and D.~J. Nott.
\newblock Variational inference for hierarchical models with conditional scale
  and skewness corrections.
\newblock \emph{Journal of Computational and Graphical Statistics},
  35:\penalty0 1221--1231, 2026.

\bibitem[Kucukelbir et~al.(2017)Kucukelbir, Tran, Ranganath, Gelman, and
  Blei]{kucukelbir2017automatic}
A.~Kucukelbir, D.~Tran, R.~Ranganath, A.~Gelman, and D.~M. Blei.
\newblock Automatic differentiation variational inference.
\newblock \emph{Journal of Machine Learning Research}, 18\penalty0
  (14):\penalty0 1--45, 2017.

\bibitem[Kullback and Leibler(1951)]{kullback1951information}
S.~Kullback and R.~A. Leibler.
\newblock On information and sufficiency.
\newblock \emph{The Annals of Mathematical Statistics}, 22\penalty0
  (1):\penalty0 79--86, 1951.

\bibitem[Ma and Genton(2004)]{ma2004flexible}
Y.~Ma and M.~G. Genton.
\newblock Flexible class of skew-symmetric distributions.
\newblock \emph{Scandinavian Journal of Statistics}, 31\penalty0 (3):\penalty0
  459--468, 2004.

\bibitem[Minka(2013)]{minka2013expectation}
T.~P. Minka.
\newblock Expectation propagation for approximate {B}ayesian inference.
\newblock In \emph{Proceedings of the 17th Conference on Uncertainty in
  Artificial Intelligence}, volume~17, pages 362--369, 2013.

\bibitem[Neal(2011)]{neal2011mcmc}
R.~M. Neal.
\newblock {MCMC} using hamiltonian dynamics.
\newblock In S.~Brooks, A.~Gelman, G.~L. Jones, and X.-L. Meng, editors,
  \emph{Handbook of Markov Chain Monte Carlo}, pages 113--162. Chapman and
  Hall, 2011.

\bibitem[Opper and Archambeau(2009)]{opper2009variational}
M.~Opper and C.~Archambeau.
\newblock The variational {Gaussian} approximation revisited.
\newblock \emph{Neural Computation}, 21\penalty0 (3):\penalty0 786--792, 2009.

\bibitem[Owen(2013)]{owen2013monte}
A.~B. Owen.
\newblock \emph{Monte Carlo Theory, Methods and Examples}.
\newblock Stanford, 2013.

\bibitem[Papamakarios et~al.(2021)Papamakarios, Nalisnick, Rezende, Mohamed,
  and Lakshminarayanan]{papamakarios2021normalizing}
G.~Papamakarios, E.~Nalisnick, D.~J. Rezende, S.~Mohamed, and
  B.~Lakshminarayanan.
\newblock Normalizing flows for probabilistic modeling and inference.
\newblock \emph{Journal of Machine Learning Research}, 22\penalty0
  (57):\penalty0 1--64, 2021.

\bibitem[Pozza et~al.(2026)Pozza, Durante, and Szab{\'o}]{pozza2026skew}
F.~Pozza, D.~Durante, and B.~Szab{\'o}.
\newblock Skew-symmetric approximations of posterior distributions.
\newblock \emph{Journal of the Royal Statistical Society Series B}, 88\penalty0
  (4):\penalty0 1181--1209, 2026.

\bibitem[Rezende and Mohamed(2015)]{rezende2015variational}
D.~Rezende and S.~Mohamed.
\newblock Variational inference with normalizing flows.
\newblock In \emph{Proceedings of the 32nd International Conference on Machine
  Learning}, volume~37 of \emph{Proceedings of Machine Learning Research},
  pages 1530--1538. PMLR, 2015.

\bibitem[Rigon et~al.(2019)Rigon, Durante, and Torelli]{rigon2019bayesian}
T.~Rigon, D.~Durante, and N.~Torelli.
\newblock Bayesian semiparametric modelling of contraceptive behaviour in india
  via sequential logistic regressions.
\newblock \emph{Journal of the Royal Statistical Society Series A},
  182\penalty0 (1):\penalty0 225--247, 2019.

\bibitem[Robert and Roberts(2021)]{robert2021rao}
C.~P. Robert and G.~Roberts.
\newblock Rao--blackwellisation in the {M}arkov chain {M}onte {C}arlo era.
\newblock \emph{International Statistical Review}, 89\penalty0 (2):\penalty0
  237--249, 2021.

\bibitem[Robert et~al.(2004)Robert, Casella, and Casella]{robert2004monte}
C.~P. Robert, G.~Casella, and G.~Casella.
\newblock \emph{Monte Carlo Statistical Methods}, volume~2.
\newblock Springer, 2004.

\bibitem[Roberts and Rosenthal(1998)]{roberts1998optimal}
G.~O. Roberts and J.~S. Rosenthal.
\newblock Optimal scaling of discrete approximations to langevin diffusions.
\newblock \emph{Journal of the Royal Statistical Society: Series B},
  60\penalty0 (1):\penalty0 255--268, 1998.

\bibitem[Roberts and Tweedie(1996)]{roberts1996exponential}
G.~O. Roberts and R.~L. Tweedie.
\newblock Exponential convergence of langevin distributions and their discrete
  approximations.
\newblock \emph{Bernoulli}, 2\penalty0 (4):\penalty0 341--363, 1996.

\bibitem[Rue et~al.(2009)Rue, Martino, and Chopin]{intro_rue2009}
H.~Rue, S.~Martino, and N.~Chopin.
\newblock Approximate {Bayesian} inference for latent {Gaussian} models by
  using integrated nested {Laplace} approximations.
\newblock \emph{Journal of the Royal Statistical Society: Series B},
  71\penalty0 (2):\penalty0 319--392, 2009.

\bibitem[Salimans et~al.(2015)Salimans, Kingma, and
  Welling]{salimans2015markov}
T.~Salimans, D.~Kingma, and M.~Welling.
\newblock {Markov} chain {Monte Carlo} and variational inference: Bridging the
  gap.
\newblock In \emph{Proceedings of the 32nd International Conference on Machine
  Learning}, volume~37 of \emph{Proceedings of Machine Learning Research},
  pages 1218--1226. PMLR, 2015.

\bibitem[Simmons(2012)]{simmons2012conditional}
D.~Simmons.
\newblock Conditional measures and conditional expectation; {R}ohlin's
  disintegration theorem.
\newblock \emph{Discrete and Continuous Dynamical Systems}, 32\penalty0
  (7):\penalty0 2565--2582, 2012.

\bibitem[Spokoiny(2025)]{spokoiny2025accuracy}
V.~Spokoiny.
\newblock Inexact {Laplace} approximation and the use of posterior mean in
  {Bayesian} inference.
\newblock \emph{Bayesian Analysis}, 20:\penalty0 1303--1330, 2025.

\bibitem[Spokoiny and Panov(2025)]{intro_spokoinypanov2025}
V.~Spokoiny and M.~Panov.
\newblock Accuracy of {Gaussian} approximation for high-dimensional posterior
  distributions.
\newblock \emph{Bernoulli}, 31\penalty0 (2):\penalty0 843--867, 2025.

\bibitem[Tan and Chen(2025)]{intro_tanchen2024}
L.~Tan and A.~Chen.
\newblock Variational inference based on a subclass of closed skew normals.
\newblock \emph{Journal of Computational and Graphical Statistics}, 34\penalty0
  (2):\penalty0 422--436, 2025.

\bibitem[van~der Vaart(2000)]{van2000asymptotic}
A.~W. van~der Vaart.
\newblock \emph{Asymptotic Statistics}, volume~3 of \emph{Cambridge Series in
  Statistical and Probabilistic Mathematics}.
\newblock Cambridge University Press, 2000.

\bibitem[Vehtari et~al.(2020)Vehtari, Gelman, Sivula, Jyl{\"a}nki, Tran, Sahai,
  Blomstedt, Cunningham, Schiminovich, and Robert]{intro_vehtari2020}
A.~Vehtari, A.~Gelman, T.~Sivula, P.~Jyl{\"a}nki, D.~Tran, S.~Sahai,
  P.~Blomstedt, J.~P. Cunningham, D.~Schiminovich, and C.~P. Robert.
\newblock Expectation propagation as a way of life: A framework for {Bayesian}
  inference on partitioned data.
\newblock \emph{Journal of Machine Learning Research}, 21\penalty0
  (17):\penalty0 1--53, 2020.

\bibitem[Wang and Blei(2013)]{intro_wangblei2013}
C.~Wang and D.~M. Blei.
\newblock Variational inference in nonconjugate models.
\newblock \emph{Journal of Machine Learning Research}, 14:\penalty0 1005--1031,
  2013.

\bibitem[Wu et~al.(2020)Wu, K{\"o}hler, and No{\'e}]{wu2020stochastic}
H.~Wu, J.~K{\"o}hler, and F.~No{\'e}.
\newblock Stochastic normalizing flows.
\newblock In \emph{Advances in Neural Information Processing Systems},
  volume~33, 2020.

\bibitem[Xu et~al.(2023)Xu, Chen, and Campbell]{intro_xu2023}
Z.~Xu, N.~Chen, and T.~Campbell.
\newblock {MixFlows}: Principled variational inference via mixed flows.
\newblock In \emph{Proceedings of the 40th International Conference on Machine
  Learning}, volume 202 of \emph{Proceedings of Machine Learning Research},
  pages 38342--38376. PMLR, 2023.

\bibitem[Zhou et~al.(2024)Zhou, Grazian, and Ormerod]{intro_zhou2024}
J.~Zhou, C.~Grazian, and J.~T. Ormerod.
\newblock Tractable skew-normal approximations via matching.
\newblock \emph{Journal of Statistical Computation and Simulation}, 94\penalty0
  (5):\penalty0 1016--1034, 2024.

\end{thebibliography}

\end{document}